\documentclass[mathpazo]{cicp}
\usepackage[numbers]{natbib}
\usepackage{amsmath,amsfonts,amssymb,amsthm}
\usepackage{algorithm}
\usepackage{algorithmic}
\usepackage{enumitem}
\usepackage{graphicx}
\usepackage{capt-of}
\usepackage{float}
\usepackage{booktabs}
\usepackage{array}

\usepackage[T1]{fontenc}
\usepackage{microtype}
\usepackage{placeins}
\usepackage{needspace}
\providecommand{\theHtable}{\thetable}

\begin{document}
\title{An adaptive conservative randomized DeepONet method for two-phase flow in heterogeneous porous media}


\author[P. Li and J. Chen]{Peiqi Li\affil{1,2},
                                     Jie Chen\affil{1}\comma\corrauth}
\address{\affilnum{1}\ Department of Applied Mathematics, Xi'an Jiaotong-Liverpool University, Suzhou, 215123, P.R. China. \\
         \affilnum{2}\ Department of Mathematical Sciences, University of Liverpool, Liverpool, L69 3BX, UK.}
\emails{{\tt Peiqi.Li23@student.xjtlu.edu.cn} (P.~Li),
        {\tt Jie.Chen01@xjtlu.edu.cn} (J.~Chen)}

\begin{abstract}
In this work, we propose an adaptive conservative randomized DeepONet method for two-phase flow in strongly heterogeneous porous media. 
A parameter-aware partition initializes local branch-trunk random features with fixed hidden-layer parameters. 
Conservative projection and basis compression construct a divergence-free flux correction space, and linear least squares determines its coefficients at each pressure stage. 
Pressure is then recovered from the resulting flux, which drives saturation transport within the IMPES scheme. 
During time advancement, constitutive defects guide local refinement, candidate redistribution, and augmentation, adapting subdomian geometry and feature allocation from an initial budget of 1024 candidates. 
Our method is evaluated on SPE10 Layers 31--35 against a two-point flux approximation reference. 
At PVI=0.3, the terminal relative pressure and face-flux errors range from 0.026\% to 0.139\%, and from 1.26\% to 1.82\%, respectively. 
The pore-volume-weighted saturation RMSE ranges from $1.75\times10^{-3}$ to $3.07\times10^{-3}$. 
Across all test layers, terminal field errors are lower than those of the global static representation with high-budget candidates, and parameter-aware static representation with low-budget candidates.
\end{abstract}

\ams{65M50, 65N55, 68T07, 76S05}
\keywords{two-phase flow, heterogeneous porous media, randomized neural network (RaNN), deep operator network (DeepONet), adaptive partition, IMPES.}

\maketitle

\FloatBarrier
\Needspace{6\baselineskip}
\section{Introduction}
Two-phase flow simulation in heterogeneous porous media is an important tool for reservoir development and for the study of subsurface fluid migration \cite{lie2019introduction}. 
The spatial variation of the medium parameters and the evolution of the saturation front increase the complexity of solving the flow and transport problem. The saturation influences the pressure and Darcy velocity through the phase mobilities, and the Darcy velocity in turn controls the saturation transport; this coupling requires the numerical method to preserve local mass conservation while accurately describing the evolution of the solution fields \cite{wang2020efficient}.

Finite volume (FVM) and finite element methods (FEM) are commonly used tools for the numerical simulation of flow in porous media \cite{michel2003finite}, but repeated pressure solves and transport advancement in high-resolution heterogeneous models still incur high computational costs \cite{lie2019introduction}. 
To reduce the size of the solve, upscaling methods represent fine-scale media by equivalent parameters \cite{durlofsky1991numerical}, whereas multiscale methods (MsFEM, MsFVM and their variants) introduce fine-scale information into the coarse-scale solve through local basis functions \cite{chung2017online,efendiev2014generalized,hou1997multiscale,jiang2012mixed,jenny2003multi}. 

With the development of scientific machine learning (SciML), the related studies can be grouped into two categories according to the role of the learning model in the solution procedure. 
The first comprises full surrogates, which directly learn the mapping from inputs such as medium parameters, driving conditions, and time to the pressure and saturation solution fields or their evolution, so as to replace the target simulation procedure; representative methods include flow–transport surrogate networks, convolutional encoder–decoders, and neural operators for multiphase flow \cite{wang2020efficient,mo2019deep,wen2022u}. 
The second comprises machine-learning-assisted hybrid numerical methods, which retain the conventional numerical solution framework and use learning models to accelerate part of the computation \cite{lin2026deep,huang2024newton}. 
For example, \citeauthor{chan2018machine} use neural networks to predict multiscale basis functions, thereby reducing the computational cost of local basis construction \cite{chan2018machine}; \citeauthor{wang2023machine} select representative coarse grid blocks by clustering and predict the two-phase upscaling functions of the remaining blocks, thereby reducing the number of local flow and transport solves \cite{wang2023machine}.

The idea of fixing a random representation and determining only the output coefficients was already embodied in the early random vector functional link (RVFL) network \cite{pao1994learning}, and \citeauthor{igelnik1995stochastic} further analyzed its approximation capability from the perspective of random basis function expansions \cite{igelnik1995stochastic}. 
Subsequently, the extreme learning machine (ELM) adopted random hidden nodes together with an analytical solution for the output weights, providing a concrete realization of this class of randomized neural networks (RaNNs) \cite{huang2006extreme}. 
In the study of kernel methods, \citeauthor{rahimi2007random} proposed approximating kernel functions using explicit random features, enabling nonlinear representations to be combined with linear learning algorithms \cite{rahimi2007random}. 
These related ideas were later applied to PDE solving: \citeauthor{dong2021local} combined a local ELM with domain decomposition \cite{dong2021local}, \citeauthor{chen2022bridging} constructed the random feature method (RFM) through random feature representations, collocation, and boundary constraints \cite{chen2022bridging}, and \citeauthor{shang2023randomized} introduced randomized network representations into a Petrov–Galerkin weak-form framework \cite{shang2023randomized}. 
In the representation of parametric problems, DeepONet encodes the input function through a branch network and the spatial coordinates through a trunk network, and can be further combined with governing equation constraints \cite{lu2021learning,wang2021learning}. 
\citeauthor{jiang2025deeponet} combined the randomized representation with this branch-trunk architecture and proposed RaNN–DeepONet, in which the output coefficients are determined by least squares, thereby providing a further architectural basis for parameter-aware random feature approximation \cite{jiang2025deeponet}.

Local random feature methods organize the approximation space through domain decomposition and can be combined with discrete Galerkin discretization to achieve subdomain coupling \cite{sun2024local}. 
Basis compression and Schwarz preconditioning are used to reduce redundant features and to improve the algebraic solve, respectively \cite{shang2025overlapping}. 
For transient Darcy pressure diffusion with discontinuous high-contrast coefficients, \citeauthor{li2026domain} constructed permeability-aware partitioned random features and projected the conservative finite volume operator onto a compressed orthogonal pressure space, so as to advance the time evolution of the reduced coordinates \cite{li2026domain}. 
In addition, existing studies have used residual-driven network augmentation and handled discontinuous solutions through domain splitting, providing further ideas for the adaptive construction of random feature spaces \cite{dang2024adaptive}.

The temporal advancement of two-phase flow further raises the issue of state-dependent spatial adaptation. 
The total mobility that evolves with saturation causes the relation between pressure and the total Darcy velocity to change continuously, and the resulting total Darcy velocity in turn affects the subsequent transport. 
Therefore, the parameter field can provide a basis for the construction of the initial space, while the current flow state provides information for subsequent spatial adjustment. 
The key problem to be addressed is how to coordinate the subdomain geometry and the local candidate configuration, and how to preserve the discrete mass conservation of the flux when the approximation space is updated, so that the spatial adjustment can be coupled with the saturation advancement.

In this paper, we propose a two-phase flow solution framework that combines a randomized DeepONet architecture with adaptive domain decomposition. 
The framework uses domain-decomposed networks to generate total face flux candidates, constructs the approximation space through conservative projection and basis compression, determines the output coefficients by least squares, and recovers the pressure from the resulting flux. 
On parameter-aware initial rectangular subdomains, the constitutive defect drives local refinement, candidate redistribution, and augmentation, jointly adjusting the number of subdomains, their sizes, and the number of candidates per subdomain while keeping the underlying finite volume grid unchanged. 
The spatial update is embedded in the IMPES pressure stage, where trial and acceptance are completed while the current saturation is held fixed, and the accepted flux is then used to advance the transport. 
Through two-dimensional test cases based on Layers 31–35 of SPE10, the spatial adaptation process, the pressure and saturation accuracy, and the breakthrough time and production response are examined.

The remainder of this paper is organized as follows. Section~\ref{sec:math_form} introduces the mathematical model of two-phase flow, the finite volume discretization, and the IMPES temporal advancement. Section~\ref{sec:RaONet} presents the randomized DeepONet feature construction, the conservative flux approximation, and the pressure recovery. Section~\ref{sec:ada_partition} describes the parameter-aware subdomain initialization, the constitutive-defect-driven spatial adjustment, and its online implementation. Section~\ref{sec:results} analyzes the spatial evolution, the solution field accuracy, and the production response through the SPE10 test cases. Section~\ref{sec:summary} summarizes the main conclusions and discusses directions for future research.

\FloatBarrier
\Needspace{6\baselineskip}
\section{Mathematical Formulation of Two-Phase Flow}\label{sec:math_form}
\subsection{Model Problem and Governing Equation}

Consider two-phase oil-water flow in a bounded domain $\Omega\subset\mathbb{R}^2$ over the time interval $(0,T]$. 
Assume that the porous medium skeleton is rigid, the oil and water phases are incompressible and immiscible, and there is no mass exchange between the two phases. 
Neglecting gravity and capillary pressure, the two phases therefore share a common pressure $p(\mathbf{x},t)$. 
The porosity $\phi(\mathbf{x})$ and the absolute permeability tensor $\mathbf{K}(\mathbf{x})$ of the medium vary in space and remain unchanged during the flow process. 
For a two-dimensional medium whose principal permeability directions are aligned with the coordinate axes, the permeability tensor is expressed as
\begin{equation}
    \mathbf{K}(\mathbf{x})=\operatorname{diag}(k_x(\mathbf{x}),k_y(\mathbf{x})),\quad \mathbf{x}=(x,y)\in\Omega. \tag{2.1}
\end{equation}
Here, $k_x$ and $k_y$ are the absolute permeabilities in two coordinate directions, respectively. 
Within the computational domain, the porosity is positive and the permeability tensor is positive definite. 
Both of them are allowed to exhibit strong spatial heterogeneity.

The water and oil phases are distinguished by $\alpha\in\{w,o\}$. Let $S_\alpha$ denote the phase saturation, i.e., the fraction of the pore volume occupied by that phase, satisfying
\begin{equation}
    S_w+S_o=1. \tag{2.2}
\end{equation}

For incompressible and immiscible flow, dividing the phase mass conservation equation by the corresponding constant density yields the volume conservation form. 
The conservation law for the phases together with Darcy's law are
\begin{equation}
    \begin{aligned}
        \phi(\mathbf{x})\frac{\partial S_\alpha}{\partial t}+\nabla\cdot\mathbf{v}_\alpha&=q_\alpha,&\text{in}~\Omega\times(0,T],\\
        \mathbf{v}_\alpha&=-\mathbf{K}(\mathbf{x})\lambda_\alpha(S_w)\nabla p,&\text{in}~\Omega\times(0,T],
    \end{aligned} \tag{2.3}
\end{equation}
where $\mathbf{v}_\alpha$ is the phase Darcy velocity, $q_\alpha$ is the phase volumetric source term, with positive values indicating fluid entering and negative values indicating fluid leaving. The phase mobilities are defined as
\begin{equation}
    \lambda_w(S_w)=\frac{k_{rw}(S_w)}{\mu_w},\quad \lambda_o(S_w)=\frac{k_{ro}(S_w)}{\mu_o},\tag{2.4}
\end{equation}
where $\mu_\alpha$ denotes the phase viscosity, and $k_{r\alpha}$ is the phase relative permeability. 
The relative permeability is described in terms of the effective saturation. 
Let $S_{wc}$ be the connate water saturation and $S_{or}$ be the residual oil saturation, and assume that $S_{wc}+S_{or}<1$. 
The effective water saturation and the relative permeability relations are
\begin{equation}
    \begin{aligned}
        S_e&=\frac{S_w-S_{wc}}{1-S_{wc}-S_{or}},\\
        k_{rw}(S_w)&=S_e^{n_w},\quad k_{ro}(S_w)=(1-S_e)^{n_o},
    \end{aligned}~
    \quad S_{wc}\leq S_w\leq 1-S_{or}, \tag{2.5}
\end{equation}
where $n_w$ and $n_o$ are positive Corey exponents. 
The phase mobilities vary with saturation, which couples the pressure and the two-phase transport \cite{corey1954interrelation}.

The total Darcy velocity, mobility, and source term are defined as
\begin{equation}
    \mathbf{v}_t=\mathbf{v}_w+\mathbf{v}_o,\quad \lambda_t(S_w)=\lambda_w(S_w)+\lambda_o(S_w),\quad q_t=q_w+q_o. \notag
\end{equation}
Summing up the two-phase conservation equations and using the saturation constraint eliminates the storage term, one can obtain
\begin{equation}
    \nabla\cdot\mathbf{v}_t=q_t.\tag{2.6}
\end{equation}
Since the two phases share the pressure gradient, the total Darcy velocity satisfies $\mathbf{v}_t=-\mathbf{K}(\mathbf{x})\lambda_t(S_w)\nabla p$. 
Furthermore, define the water fractional flow function as
\begin{equation}
    f_w(S_w)=\frac{\lambda_w(S_w)}{\lambda_t(S_w)},\tag{2.7}
\end{equation}
the phase Darcy velocities can be expressed as $\mathbf{v}_\alpha=f_\alpha(S_w)\mathbf{v}_t,~\alpha\in\{w,o\}$. 
Consequently, the problem can be written as a coupled system with the common pressure and the water saturation as the primary unknowns:
\begin{equation}
    \begin{aligned}
        \mathbf{v}_t&=-\mathbf{K}(\mathbf{x})\lambda_t(S_w)\nabla p, &\text{in}~\Omega\times(0,T],\\
        q_t&=\nabla\cdot\mathbf{v}_t, &\text{in}~\Omega\times(0,T],\\
        q_w&=\phi(\mathbf{x})\frac{\partial S_w}{\partial t}+\nabla\cdot\left[ f_w(S_w)\mathbf{v}_t \right],&\text{in}~\Omega\times(0,T].
    \end{aligned}\tag{2.8}
\end{equation}

After eliminating the total Darcy velocity, the pressure equation is equivalently expressed as $-\nabla\cdot[\mathbf{K}(\mathbf{x})\lambda_t(S_w)\nabla p]=q_t$. 
With saturation held fixed, the pressure equation is elliptic with spatially varying coefficients, and its solution determines $\mathbf{v}_t$ that drives the transport process. 
The water saturation evolves through a nonlinear conservation equation and alters $\lambda_t$, thereby affecting the subsequent pressure and Darcy velocity distributions.

For any control volume $V\subseteq\Omega$, the above conservation relations admit the integral form
\begin{equation}
    \begin{aligned}
        \int_{\partial V}\mathbf{v}_t\cdot\mathbf{n}_V~ds&=\int_V q_t~d\mathbf{x},\\
        \frac{d}{dt}\int_V \phi S_w~d\mathbf{x}+\int_{\partial V}f_w(S_w)\mathbf{v}_t\cdot\mathbf{n}_V~ds&=\int_V q_w~d\mathbf{x},
    \end{aligned}\tag{2.9}
\end{equation}
where $\mathbf{n}_V$ denotes the unit outward normal vector to the boundary of the control volume. 
The first equation describes the local volumetric balance of the total fluid, and the second describes the balance among the water phase storage, the boundary transport and the source term. 
This form allows discontinuities in the saturation and preserves the flux conservation across interfaces of heterogeneous porous media \cite{chen2026locally}.

The water saturation satisfies a given initial condition, and a no-flow condition is imposed on the outer boundary:
\begin{equation}
    S_w(\mathbf{x},0)=S_{w,0}(\mathbf{x}),~\mathbf{x}\in\Omega; \quad \mathbf{v}_t\cdot\mathbf{n}=0,~(\mathbf{x},t)\in\partial\Omega\times(0,T], \notag
\end{equation}
where $\mathbf{n}$ is the outward normal vector on $\partial\Omega$, and initial saturation satisfies $S_{wc}\leq S_{w,0}\leq 1-S_{or}$. 
The no-flow ensures that neither phase crosses the outer boundary.

Under the no-flow boundary condition, integrating the total fluid conservation over $\Omega$ yields the source compatibility condition $\int_\Omega q_t(\mathbf{x},t)~d\mathbf{x}=0$. 
The pressure is determined only up to an additive constant, so its gauge is fixed by the pore-volume-weighted zero-mean condition $\int_\Omega\phi(\mathbf{x})p(\mathbf{x},t)~d\mathbf{x}=0$. 
The initial pressure is determined jointly by the saturation, source term, and the boundary conditions, and no separate initial condition for pressure needs to be specified.

\subsection{Finite-volume Discretization}
We take the cell-centered FVM to achieve the discretization. 
The domain is partitioned into $N_c$ control volumes $C_i$, with $p_i(t)$ and $S_{w,i}(t)$ denoting the cell pressure and water saturation. 
The FVM constructs local conservation through integral balance over the control volumes. 
The porosity and permeability are represented as piecewise constants within each cell, the cell pore volume is $PV_i=\phi_iV_i$ and the total source term $q_i$ and water-phase source term $q_{w,i}$ are the integrals of the corresponding volumetric source terms over the control volume. 
In the two-dimensional case, both the control volume and the face areas incorporate the prescribed layer thickness.

For an interior face $f=C_i\cap C_j$, we fix the unit normal vector $\mathbf{n}_f$ oriented from $C_i$ to $C_j$, and define the total volumetric flow rate across the face
\begin{equation}
    u_f=\int_f\mathbf{v}_t\cdot\mathbf{n}_f~dA. \tag{2.10}
\end{equation}
Therefore, $u_f$ denotes the volumetric flow rate across the cell face, with positive values corresponding to flow from $C_i$ to $C_j$.

For an orthogonal grid with the principal permeability directions aligned with the grid directions, the \textbf{t}wo-\textbf{p}oint \textbf{f}lux \textbf{a}pproximation (TPFA) is adopted. 
The transmissibility at a common face is obtained by harmonic averaging of the two one-sided half-face transmissibilities. 
The discrete relation incorporating the saturation-dependent total mobility is
\begin{equation}
    u_f=T_f(\mathbf{S}_w)(p_i-p_j),\quad T_f(\mathbf{S}_w)=\left[ \frac{1}{\tau_{if}\lambda_t(S_{w,i})}+\frac{1}{\tau_{jf}\lambda_t(S_{w,j})} \right]^{-1},\tag{2.11}
\end{equation}
where $\mathbf{S}_w$ is the vector of cell water saturation, and the half-face transmissibilities are defined as
\begin{equation}
    \tau_{if}=\frac{A_f\mathbf{n}_f^\top\mathbf{K}_i\mathbf{n}_f}{d_{if}},\quad \tau_{jf}=\frac{A_f\mathbf{n}_f^\top\mathbf{K}_j\mathbf{n}_f}{d_{jf}},\tag{2.12}
\end{equation}
where $A_f$ is the face area, $d_{if}$ and $d_{jf}$ are the normal distances from the centers of the adjacent cells to the common face.

The water-phase face flux is approximated using an upwind scheme according to the direction of the total flux. 
The upwind-selected saturation and water-phase flux are
\begin{equation}
    S_{w,f}^{\mathrm{up}}=\begin{cases}
        S_{w,i},& u_f\geq0,\\
        S_{w,j},& u_f<0,
    \end{cases}
    \quad u_{w,f}=f_w(S_{w,f}^{\mathrm{up}})u_f. \tag{2.13}
\end{equation}
Adjacent control volumes share the same face flux and incorporate it into their respective conservation equations with opposite signs, so that the contributions of interior faces cancel each other upon summation over the entire domain.

Let the number of interior faces be $N_f$, and define the discrete divergence matrix $B\in\mathbb{R}^{N_c\times N_f}$. 
For a face oriented from $C_i$ to $C_j$, the corresponding column has $+1$ in row $i$, $-1$ in row $j$, and zeros elsewhere. 
Let $M=\operatorname{diag}(PV_i)$ and $R(\mathbf{S}_w)=\operatorname{diag}(T_f^{-1})$. Then the spatial semi-discrete system is
\begin{equation}
    \begin{aligned}
        R(\mathbf{S}_w)\mathbf{u}-B^\top\mathbf{p}&=0,\\
        B\mathbf{u}&=\mathbf{q},\\
        M\frac{d\mathbf{S}_w}{dt}+B\mathbf{u}_w&=\mathbf{q}_w,
    \end{aligned}\tag{2.14}\label{eq:semi_discrete}
\end{equation}
where $\mathbf{p}$, $\mathbf{u}$, and $\mathbf{u}_w$ are the vectors of cell pressures, total face fluxes, and water-phase face fluxes, respectively. 
The three equations correspond to the discrete Darcy constitutive relation, the local conservation of total fluid, and the water-phase transport. 
The face fluxes on the no-flow boundary are taken to be zero, so the flux vectors contain only interior faces. 
The source compatibility condition and the pressure gauge are $\mathbf{1}^\top\mathbf{q}=0$ and $\sum_{i=1}^{N_c}PV_ip_i=0$, respectively. 
\eqref{eq:semi_discrete} retains continuous time, its temporal discretization and sequential solution procedure will be presented in the next subsection.

\subsection{Time Advancement via IMPES}
The IMPES scheme is adopted for time marching. At each pressure update time, the mobilities and face transmissibilities are computed from the current saturation, and the pressure and total flux are solved; subsequently, the total flux is held fixed, and the saturation is advanced through explicit Euler substeps. At each transport substep, the upwind water-phase fluxes and phase source terms are recomputed, and the step size is selected according to the local CFL condition, the saturation bounds, and the remaining advancement time. Upon reaching the next pressure update time, the pressure stage is re-solved using the updated saturation, and this procedure continues until the terminal time. This sequential advancement procedure is given in Algorithm~\ref{alg:impes}.

\begin{algorithm}[H]
\caption{IMPES time-marching workflow}
\label{alg:impes}
\begin{algorithmic}[1]
\STATE \textbf{Input:} Model data, initial saturation $\mathbf S_w^0$, and pressure update times $0=t^0<\cdots<t^N=T$.
\STATE \textbf{Output:} Pressure, total face flux, and saturation at the pressure update times.
\STATE \textbf{Step 1. Initialization.} Set the saturation to $\mathbf S_w^0$.
\STATE \textbf{Step 2. Time loop.} For $n=0,\ldots,N-1$, do:
\STATE \quad \textbf{Pressure solve.} Update the flow coefficients from $\mathbf S_w^n$ and solve for pressure $\mathbf p^n$ and total flux $\mathbf u^n$.
\STATE \quad \textbf{Saturation update.} Hold $\mathbf u^n$ fixed and advance saturation explicitly from $\mathbf S_w^n$ to $\mathbf S_w^{n+1}$.
\STATE \textbf{Step 3. Finalization.} Compute the terminal pressure and total flux from $\mathbf S_w^N$.
\end{algorithmic}
\end{algorithm}

\FloatBarrier
\Needspace{6\baselineskip}
\section{Randomized Deep Operator Network Representation}\label{sec:RaONet}
In this section, we discuss the construction of face fluxes using a randomized DeepONet architecture, which encodes the medium parameters and spatial coordinates into fixed random features to form a conservative flux basis for the pressure stage of the two-phase flow.

\begin{figure}[htbp]
    \centering    
    \includegraphics[width=1.0\linewidth,height=0.78\textheight,keepaspectratio]{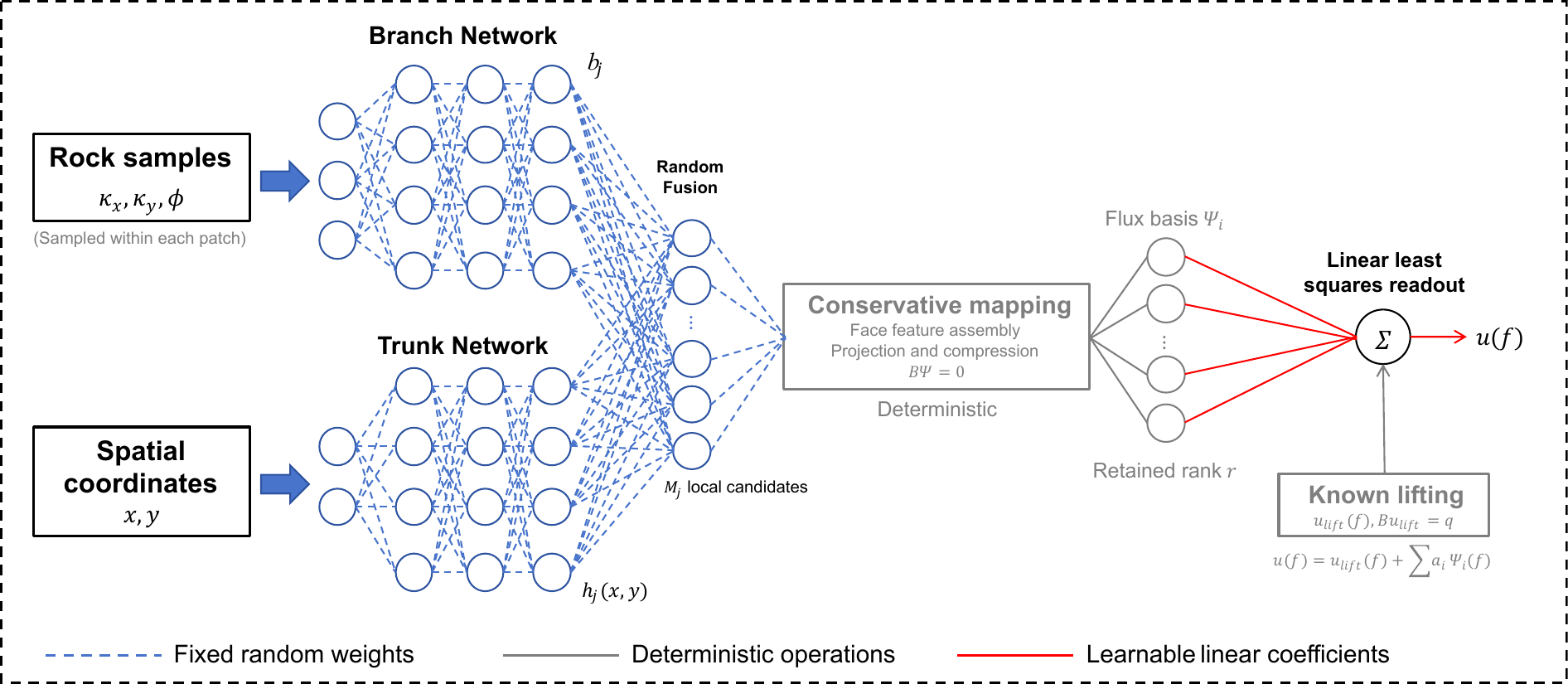}
    \caption{Randomized DeepONet architecture for conservative face-flux approximation.}
    \label{fig:network}
\end{figure}

\subsection{Construction of Random Features}
DeepONet processes the sampled values of the input function and the output locations through a branch network and a trunk network, respectively, providing a branch-trunk framework for function representations that depend on parameter fields \cite{lu2021learning}. 
A randomized network fixes the hidden-layer parameters and solves only for the linear expansion coefficients, which can be used to reduce the number of parameters to be optimized in the network-based solution process \cite{dong2021local}. 
In this section, this framework is adopted to generate candidate flux features, and the overall architecture is shown in Figure~\ref{fig:network}.

Consider a given partition $\{\Omega_j\}_{j=1}^{N_p}$, where each subdomain consists of complete finite volume cells. 
Within $\Omega_j$, sensor locations $\{\mathbf{s}_{j,m}\}_{m=1}^{N_s}$ are placed to collect the parameter fields $k_x$, $k_y$ and $\phi$. 
The permeabilities are first subjected to a dimensionless logarithmic transformation, and are then standardized separately together with the porosity. 
The branch-input standardization statistics are fitted to the active cells of Layer 31 and retained for Layers 31--35. 
Let the processed parameters be $\hat{k}_x$, $\hat{k}_y$ and $\hat{\phi}$, the branch input vector is defined as
\begin{equation}
    \boldsymbol{\zeta}_j=\operatorname{vec}\left(\left[\hat{k}_x(\mathbf{s_{j,m}}),\hat{k}_y(\mathbf{s}_{j,m}),\hat{\phi}(\mathbf{s}_{j,m})\right]_{m=1}^{N_s}\right)\in\mathbb{R}^{3N_s}.\tag{3.1}
\end{equation}
where \texttt{vec} denotes column-wise vectorization. 
The parameter values at the sensors are taken from the nearest flow cell within the subdomain. 
The spatial coordinates are transformed into local reference coordinates $\boldsymbol{\xi}_j(\mathbf{x})\in[-1,1]^2$ via an affine mapping.

The branch network and the trunk network generate the parameter encoding and the spatial encoding, respectively:
\begin{equation}
    \mathbf{b}_j=\mathcal{B}(\boldsymbol{\zeta}_j)\in\mathbb{R}^{d_b},\quad \mathbf{h}_j(\mathbf{x})=\mathcal{T}(\boldsymbol{\xi}_j(\mathbf{x}))\in\mathbb{R}^{d_t}. \tag{3.2}
\end{equation}

Both networks employ two hidden layers with \texttt{tanh} activation, whose layer-wise mapping is
\begin{equation}
    \mathbf{z}^{(\ell)}=\operatorname{tanh}\left(
    W^{(\ell)}\mathbf{z}^{(\ell-1)}+\mathbf{c}^{(\ell)}
    \right),~\ell=1,2. \tag{3.3}
\end{equation}
The entries of $W^{(\ell)}$ are sampled from $\mathcal N(0,1/d_{\ell-1})$, where $d_{\ell-1}$ is the input width. 
Hidden-layer biases are sampled from $\mathcal N(0,0.2^2)$. 
The branch and trunk network parameters are shared across subdomains. Following the randomized branch-trunk architecture in \cite{jiang2025deeponet}, we construct parameter-conditioned random features for the approximation of total face fluxes.
\begin{remark}[On the shared part of our method]
    The branch and trunk networks are shared across subdomains, and their randomly initialized hidden parameters remain fixed throughout each simulation.
\end{remark}

On subdomain $\Omega_j$, we set $M_j$ candidate features, and the $\ell$-th feature is written as
\begin{equation}
    F_{j,\ell}(\mathbf{x})=\operatorname{tanh}\left[
    s_{j,\ell}\frac{\mathbf{w}_{j,\ell,1}^\top\mathbf{h}_j(\mathbf{x})}{\sqrt{d_t}}+
    \alpha\frac{\mathbf{w}_{j,\ell,2}^\top\mathbf{b}_j}{\sqrt{d_b}}+\beta_{j,\ell}
    \right]. \tag{3.4}
\end{equation}
where $\mathbf{w}_{j,\ell,1}$ and $\mathbf{w}_{j,\ell,2}$ have independent standard normal entries and $\beta_{j,\ell}$ is uniform on $[-1,1]$. 
The scales $s_{j,\ell}$ cycle through $(1,2,3)$, and $\alpha=1$. 
For a fixed patch and parameter field, $\mathbf b_j$ is constant in space. 
Its contribution gives the parameter-dependent offset
\begin{equation}
 \widetilde\beta_{j,\ell}=\beta_{j,\ell}
 +\alpha\frac{\mathbf w_{j,\ell,2}^{\mathsf T}\mathbf b_j}{\sqrt{d_b}}. \tag{3.5}
\end{equation}
The feature is the final tanh activation of the scaled trunk signal plus this offset. 
For each candidate, random draws are taken in the order trunk vector, branch vector, fusion bias, and direction. 
Refinement maps the sensor layout and trunk coordinates to each child patch, updating both encodings. 
The branch and trunk hidden weights remain fixed during these updates. 

To convert the scalar features into face flux candidates, let $\mathcal{F}_j$ denote the set of interior faces whose adjacent cells both belong to $\Omega_j$ and assign each feature a fixed unit direction $\mathbf{d}_{j,\ell}$ obtained by normalizing a two-dimensional standard Gaussian vector. 
The entries of the candidate matrix are defined as
\begin{equation}
    G_{f,(j,\ell)}=
\chi_{\mathcal F_j}(f)
\frac{T_f^K}{\operatorname{median}_{g}(T_g^K)}
\left(\mathbf n_f^{\mathsf T}\mathbf d_{j,\ell}\right)
F_{j,\ell}(\mathbf x_f), \tag{3.6}
\end{equation}
where $\mathbf{x}_f$ and $\mathbf{n}_f$ are the face center and the fixed normal vector, respectively, $T_f^K$ is the face transmissibility involving only the absolute permeability and the grid geometry, and $\chi_{\mathcal{F}_j}$ is the indicator function. 
Collecting all candidates, one can obtain
\begin{equation}
    G\in\mathbb{R}^{N_f\times N_{\text{cand}}},\quad N_{\text{cand}}=\sum_{j=1}^{N_p}M_j.\tag{3.7}
\end{equation}
The branch encoding incorporates coefficient-field information into these flux features. 
Their combination coefficients are determined by the governing equations at each pressure stage. 
The matrix represents the raw candidate space for the total face flux.

\subsection{Conservative Flux Solve}
To make the flux corrections satisfy the discrete divergence-free constraint, the candidate matrix is projected onto the null space of the discrete divergence matrix $B$:
\begin{equation}
    P_{\operatorname{div}}=I-B^\top(BB^\top)^\dagger B,\quad C=P_{\operatorname{div}}G, \tag{3.8}
\end{equation}
where $^\dagger$ denotes the Moore–Penrose pseudoinverse. 
After projection, we have $BC=0$, so any linear combination of the candidate fluxes leaves the net cell source term unchanged. 
The raw candidates have local support, whereas the projected flux corrections are defined on the global set of interior faces.

The random features may exhibit near-linear dependence, which affects the effective dimension of the approximation space and the conditioning of the linear solve. 
Related issues have been discussed \cite{chen2024optimization,shang2025overlapping} on basis function compression for randomized networks and on high-accuracy least squares. 
Using the fixed reference flow resistance
\begin{equation}
    R_0=\operatorname{diag}_f\!\left(\frac{\mu_o}{T_f^K}\right),\quad \hat{R}_0=\frac{R_0}{\operatorname{median}_f(R_{0,ff})}.\tag{3.9}
\end{equation}
the zero columns of $C$ are removed, and the remaining columns are normalized in the $\hat{R}_0$-weighted norm to obtain $\bar{C}$. 
A weighted singular value decomposition (SVD) is then performed:
\begin{equation}
    \hat{R}_0^{1/2}\bar{C}=U\Sigma V^\top,\quad \mathbf{\Psi}=\bar{C}V_r\Sigma_r^{-1}. \tag{3.10}
\end{equation}
The singular directions satisfying $\sigma_\ell>\varepsilon_{\text{rank}}\sigma_1$ are retained, with $r$ denoting the final effective dimension. 
The resulting flux basis satisfies
\begin{equation}
    B\mathbf{\Psi}=0,\quad \mathbf{\Psi}^\top\hat{R}_0\mathbf{\Psi}=I. \tag{3.11}
\end{equation}

Compression is followed by a relative divergence check with tolerance $10^{-8}$. 
If this check fails, the compressed basis is projected onto the divergence-free space twice more. 
Weighted Cholesky orthogonalization is then applied under $\hat{R}_0$, without changing the singular-value truncation criterion. 
The repaired basis must pass the relative divergence check and a weighted Gram-matrix check, both with tolerance $10^{-8}$.

For the total source term $\mathbf{q}$, which remains unchanged during the temporal advancement, a particular flux $\mathbf{u}_{\text{lift}}$ satisfying the source constraint is constructed. 
Under the reference flow resistance, one solves
\begin{equation}
    \begin{aligned}
        BR_0^{-1}B^\top\mathbf{p}_{\text{lift}}&=\mathbf{q},\\
        \mathbf{u}_{\text{lift}}&=R_0^{-1}B^\top\mathbf{p}_{\text{lift}},
    \end{aligned}
    \tag{3.12}
\end{equation}
where the reference pressure adopts the pore-volume-weighted zero-mean gauge. The total flux is approximated as
\begin{equation}
    \mathbf{u}=\mathbf{u}_{\text{lift}}+\mathbf{\Psi a},\quad B\mathbf{u}=\mathbf{q} \tag{3.13}
\end{equation}
The particular solution accounts for the net flow rate required by the given source term, while the divergence-free basis functions adjust the flux distribution within the domain, so that the conservation constraint is decoupled from the solution of the combination coefficients.

At the pressure update time $t^n$, the flow resistance matrix $R^n=R(\mathbf{S}_w^n)$ is constructed from the current saturation. 
The complete discrete pressure-flux problem can be formulated as an energy minimization under the conservation constraint
\begin{equation}
    \min_{B\mathbf{u}=\mathbf{q}}\frac{1}{2}\mathbf{u}^\top R^n\mathbf{u}. \tag{3.14}
\end{equation}
Restricting the flux to the above affine approximation space yields the linear least-squares problem
\begin{equation}
\mathbf a^n
=
\arg\min_{\mathbf a}
\left\|
(R^n)^{1/2}
\left(\mathbf u_{\mathrm{lift}}+\boldsymbol\Psi\mathbf a\right)
\right\|_2^2. \tag{3.15}
\end{equation}
Its stationarity condition is
\begin{equation}
    \boldsymbol\Psi^{\mathsf T}R^n
\left(\mathbf u_{\mathrm{lift}}+\boldsymbol\Psi\mathbf a^n\right)
=\mathbf0.\tag{3.16}
\end{equation}

The solution process determines only the combination coefficients of the flux basis, while the internal parameters of the random network remain fixed. 
After the total face flux is obtained from $\mathbf{u}^n=\mathbf{u}_{\text{lift}}+\mathbf{\Psi a}$, the cell pressures are recovered by fitting the face pressure differences:
\begin{equation}
\mathbf p^n=\arg\min_{\mathbf p:\,\sum_iPV_i p_i=0}\left\|B^{\mathsf T}\mathbf p-R^n\mathbf u^n\right\|_2^2. \tag{3.17}
\end{equation}

Pressure recovery minimizes the unweighted face pressure-difference residual under the zero-mean gauge. 
The affine flux representation enforces the total fluid balance, and its flux drives explicit saturation transport. 
At each pressure stage, the current saturation updates the flow resistance, the linear coefficients, and the recovered pressure.

 \FloatBarrier
 \Needspace{6\baselineskip}
 \section[Adaptive Domain Decomposition for Random Feature Approximation]{Adaptive Domain Decomposition\\for Random Feature Approximation}\label{sec:ada_partition}

In this section, we present an adaptive domain decomposition strategy for random feature approximation, comprising parameter-aware partition initialization, constitutive-defect-driven space adaptation, and online updates within the IMPES framework.

\subsection{Parameter-aware Initial Partition}

\begin{algorithm}[H]
\caption{Parameter-aware rectangular partition initialization}
\label{alg:partition-initialization}
\begin{algorithmic}[1]
\STATE \textbf{Input:} Active-cell graph $\mathcal G$,
coefficient fields, grid geometry, weights $\boldsymbol\omega$,
target patch count $N_0$, and geometry constraints.
\STATE \textbf{Output:} An initial partition $\mathcal P$
containing $N_0$ rectangular patches with connected active cells.

\STATE \textbf{Step 1.} Check the connectivity of $\mathcal G$;
if disconnected, report infeasible initialization and stop.
\STATE Construct standardized weighted features $\mathbf g_i$.
\STATE Set $\mathcal P\leftarrow[P_0]$,
where $P_0$ is the full-grid rectangle.
\STATE Cache
$\mathcal C_{\mathrm{cut}}(P_0)
\leftarrow\operatorname{BestCut}(P_0)$.

\STATE \textbf{Step 2.} While $|\mathcal P|<N_0$, do:
\STATE \quad Select the first stored patch $P^\star$
attaining the largest valid cached gain.
\STATE \quad If no cached cut is valid,
report an infeasible target $N_0$ and stop.
\STATE \quad Obtain children $(P_1,P_2)$
from $\mathcal C_{\mathrm{cut}}(P^\star)$.
\STATE \quad Replace $P^\star$ by $P_1$
and append $P_2$ to $\mathcal P$.
\STATE \quad Update active-cell membership
and costs $J_{\mathrm{par}}(P_1),J_{\mathrm{par}}(P_2)$.
\STATE \quad Cache
$\mathcal C_{\mathrm{cut}}(P_1)
\leftarrow\operatorname{BestCut}(P_1)$
and
$\mathcal C_{\mathrm{cut}}(P_2)
\leftarrow\operatorname{BestCut}(P_2)$.
\STATE End while.

\STATE \textbf{Step 3.} Sort rectangles by
$(y_{\min},x_{\min},y_{\max},x_{\max})$.
\STATE Assign active-cell patch IDs
and verify complete coverage and connectivity.
\STATE Return $\mathcal P$.
\end{algorithmic}
\end{algorithm}

The initial partition is constructed according to the spatial variation of the medium parameters, so that the parameter differences within each subdomain are controlled. 
Rectangular subdomains aligned with the finite volume grid are adopted, with the partition boundaries placed along cell faces, and the underlying control volumes remain unchanged. 
Let $\mathcal{G}$ denote the adjacency graph of the active flow cells, in which a graph connection is established between adjacent cells that have a positive transmissibility. 
The active flow region is required to be connected, and the connectivity of the active cells within each subdomain is preserved during the partitioning process.

For an active cell $i$, the parameter descriptor vector is constructed as
\begin{equation}
\mathbf f_i=
\left[
\log_{10}\!\left(\frac{k_{x,i}}{k_{\mathrm{ref}}}\right),
\log_{10}\!\left(\frac{k_{y,i}}{k_{\mathrm{ref}}}\right),
\log_{10}\!\left(\frac{k_{x,i}}{k_{y,i}}\right),
\phi_i
\right]^{\mathsf T},\tag{4.1}
\end{equation}
where $k_{\text{ref}}>0$ is a reference permeability, and the permeability ratio is used to describe the local anisotropy. Each component is standardized and weighted, and written as
\begin{equation}
g_{i,c}=\sqrt{\omega_c}\,\frac{f_{i,c}-\overline f_c}{\sigma_c^{\mathrm{par}}},\qquad c=1,\ldots,4. \tag{4.2}
\end{equation}
Here, $\bar{f}_c$ and $\sigma_c^{\mathrm{par}}$ are the mean and standard deviation of the parameter over the active cells, respectively. 
The scaling factor for a constant channel is taken to be 1, the weights satisfy $\omega_c\geq0$ and $\sum_c\omega_c>0$. 
The weighted standardized vector is denoted by $\mathbf{g}_i$.

Let $\mathcal{I}(P)$ denote the set of active cells within a rectangular subdomain $P$, and measure the parameter dispersion by the weighted squared deviation within the subdomain
\begin{equation}
    J_{\mathrm{par}}(P)=\sum_{i\in\mathcal I(P)}\left\|\mathbf g_i-\overline{\mathbf g}_P\right\|_2^2,\qquad\overline{\mathbf g}_P=\frac{1}{|\mathcal I(P)|}\sum_{i\in\mathcal I(P)}\mathbf g_i. \tag{4.3}
\end{equation}

For a candidate split that partitions a parent subdomain $P$ into $P_1$ and $P_2$, define the gain 
\begin{equation}
    \Delta J_{\mathrm{par}}(P;P_1,P_2)=\max\left\{J_{\mathrm{par}}(P)-J_{\mathrm{par}}(P_1)-J_{\mathrm{par}}(P_2),\,0\right\}. \tag{4.4}
\end{equation}

\begin{figure}[htbp]
    \centering
    \includegraphics[width=1.0\linewidth,height=0.78\textheight,keepaspectratio]{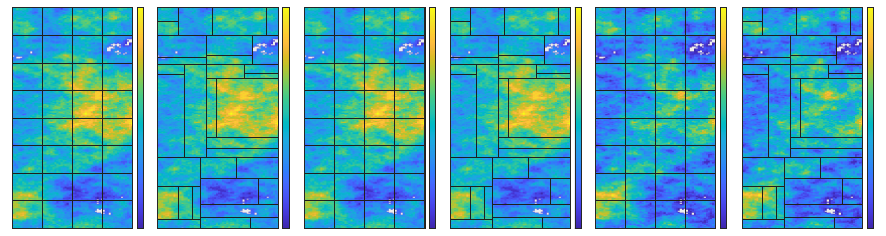}
    \caption{Uniform and parameter-aware initial partitions for SPE10 Layer 31. For each pair from left to left: $\log_{10}(k_x)$, $\log_{10}k_y$, porosity.}
    \label{fig:layer31_init_partition}
\end{figure}

Candidate splits are searched along the two coordinate directions and are subject to the constraints of minimum edge length, minimum number of active cells, maximum physical aspect ratio, and connectivity of the subdomains. 
For each parent subdomain, the feasible split with the largest gain is selected; when gains are equal, preference is given in turn to the split with a more balanced number of active cells and a smaller maximum aspect ratio, and the order is then determined by direction and position.

We start from a rectangle covering the entire grid, a greedy strategy is employed to perform successive splits until a prescribed initial number of subdomains $N_0$ is reached. 
The best split of a subdomain $P$ and its gain are cached in $\mathcal{C}_{\text{cut}}(P)$, and only the caches of the newly generated subdomains are updated at each step.

If a feasible split currently exists, the partitioning may continue even when its gain is zero. 
If no feasible split exists for any subdomain, the target number of subdomains is reported as unattainable. 
After the partitioning is completed, the rectangles are sorted, the subdomain index of each cell is assigned, and the coverage and connectivity are checked.

The initial number of candidates adopts the same configuration $M_0$ for each subdomain, corresponding to a total candidate budget $N_0M_0$. 
The initialization procedure is given in Algorithm~\ref{alg:partition-initialization}, and an example of partition is shown in Figure~\ref{fig:layer31_init_partition}.

\begin{remark}[On the fixed sensor layout]
    Subdomains of different sizes employ the same number of branch sensors. Suppose each subdomain uses $n_x^s\times n_y^s$ sensors, whose total number is $N_s=n_x^sn_y^s$, consistent with the number of sensors in the branch input. The same reference layout is mapped onto the sampling rectangle of each subdomain. For the sampling range $[x_j^-,x_j^+]\times[y_j^-,y_j^+]$, the sensor locations are
    \begin{equation}
    \begin{aligned}
    x_{j,a}&=x_j^-+\frac{a-\tfrac12}{n_x^s}(x_j^+-x_j^-),&&a=1,\ldots,n_x^s,\\y_{j,b}&=y_j^-+\frac{b-\tfrac12}{n_y^s}(y_j^+-y_j^-),&&b=1,\ldots,n_y^s. 
    \end{aligned}\tag{4.5}
    \end{equation}
    Consequently, the total number of sensors is the same for every subdomain, whereas the nominal physical spacings \((x_j^+-x_j^-)/n_x^s\) and \((y_j^+-y_j^-)/n_y^s\) vary with the subdomain size. The parameter values are taken from the nearest active cell within the subdomain, and since multiple sensors may map to the same cell, the number of independently sampled cells need not be the same. This layout provides a fixed-dimensional parameter input to the branch network across subdomains of different sizes.
\end{remark}

\subsection{Constitutive Defect-driven Spatial Adaptation}
\begin{algorithm}[H]
\caption{Constitutive-defect-driven space adaptation}
\label{alg:space-adaptation}
\begin{algorithmic}[1]
\STATE \textbf{Input:} Fixed saturation $\mathbf S_w$,
space $\mathcal S$, defect targets, budget cap,
policy $\pi$, and maximum rounds $N_{\mathrm{ad}}$.
\STATE \textbf{Output:} Accepted space, pressure--flux
solution, and termination status.

\STATE \textbf{Step 1.} Solve in $\mathcal S$;
check conservation and stationarity;
evaluate $\eta_E,\eta_0$.

\STATE \textbf{Step 2.} For $k=1,\ldots,N_{\mathrm{ad}}$, do:
\STATE \quad If both defect targets are met, stop.
\STATE \quad Generate prioritized reallocation,
local-refinement, and budget-feasible enrichment candidates.
\STATE \quad Set $\mathcal S_{\mathrm{best}}\leftarrow\emptyset$.
\STATE \quad For each candidate $\widehat{\mathcal S}$, do:
\STATE \quad\quad Skip enrichment when permitted by $\pi$.
\STATE \quad\quad Build and compress the conservative basis;
solve at the same $\mathbf S_w$.
\STATE \quad\quad Check conservation and stationarity;
evaluate $\widehat\eta_E,\widehat\eta_0$.
\STATE \quad\quad If the trial is admissible under $\pi$
and either $\mathcal S_{\mathrm{best}}=\emptyset$
or the trial is preferred:
\STATE \quad\quad\quad Store the trial space, basis,
solution, and indicators as the best candidate.
\STATE \quad End for.
\STATE \quad If $\mathcal S_{\mathrm{best}}=\emptyset$, stop.
\STATE \quad Commit the best candidate and its associated state.
\STATE End for.

\STATE \textbf{Step 3.} Return the accepted space,
solution, and termination status.
\end{algorithmic}
\end{algorithm}

For a given saturation $\mathbf{S}_w$, let the current approximation space be denoted by $\mathcal{S}=\mathcal{S}(\mathcal{P},\{M_j\})$, where $\mathcal{P}$ is the set of subdomains and $M_j$ is the number of random feature candidates in the $j$-th subdomain. 
The conservative flux representation satisfies the discrete mass balance, while the error induced by the finite-dimensional approximation is measured by the defect of the discrete Darcy equation
\begin{equation}
    \mathbf{d}=\mathbf{B}^\top\mathbf{p}-\mathbf{Ru},\quad \eta_E=\frac{(\mathbf{d}^\top\mathbf{R}^{-1}\mathbf{d})^{1/2}}{(\mathbf{u}^\top\mathbf{Ru})^{1/2}},\quad \eta_0=\frac{\|\mathbf{d}\|_2}{\|\mathbf{Ru}\|_2}, \tag{4.6}
\end{equation}
where $\mathbf{R}=\mathbf{R}(\mathbf{S}_w)$. 
These indicators require no reference solution and reflect the relative constitutive defect in the energy-weighted and ordinary Euclidean norms, respectively.

To locate the regions requiring enhancement, the defect contribution of each interior face is distributed equally to its two adjacent control volumes. 
The local contribution of a subdomain $P_j$ is defined as
\begin{equation}
    E_j=\frac{1}{2}\sum_{i\in\mathcal{I}(P_j)}\sum_{f\in\partial C_i\cap\mathcal{F}_{\text{int}}}T_fd_f^2,\quad \sum_jE_j=\mathbf{d}^\top\mathbf{R}^{-1}\mathbf{d}. \tag{4.7}
\end{equation}

Define the cellwise defect energy and the plotted local quantity by
\begin{equation}
 e_i=\frac12\sum_{f\in\partial C_i\cap\mathcal F_{\rm int}}T_fd_f^2,
 \qquad
 \rho_i=100\sqrt{\frac{e_i}{\mathbf u^{\mathsf T}R\mathbf u}},
 \qquad
 \sum_i\left(\frac{\rho_i}{100}\right)^2=\eta_E^2.
 \tag{4.8}\label{eq:local-defect-colour}
\end{equation}
Here $E_j=\sum_{i\in\mathcal I(P_j)}e_i$. 
The defect maps display $\rho_i$ in percent; the subdomain priority uses the energy share $\theta_j=E_j/\sum_kE_k$.

Let $n_j=|\mathcal I(P_j)|$, $J_j=J_{\rm par}(P_j)$, and let $\delta_j^{\rm sens}$ be the maximum distance from a branch sensor to its nearest active-cell center in $P_j$. 
The priority weights are
\begin{equation}
 w_j=\theta_j
 +0.1\frac{n_j}{\sum_kn_k}
 +0.1\frac{J_j}{\sum_kJ_k}
 +0.1\frac{\delta_j^{\rm sens}}{\sum_k\delta_k^{\rm sens}}.
 \tag{4.9}\label{eq:proposal-priority}
\end{equation}
The parameter and sensor-distance terms are included when their sums are positive. 
For zero total defect energy, $\theta_j=1/N_p$. Patches are ordered by decreasing $w_j$, with ties resolved by patch index.

We use a deterministic integer allocation $\operatorname{Alloc}(\mathbf w;N,m)$ for total budget $N$ and per-patch minimum $m$. 
For $P$ recipients, define
\begin{equation}
 \nu_j=(N-Pm)\frac{w_j}{\sum_kw_k},\qquad
 M'_j=m+\lfloor\nu_j\rfloor+\epsilon_j.
 \tag{4.10}\label{eq:integer-allocation}
\end{equation}
The remaining $N-Pm-\sum_j\lfloor\nu_j\rfloor$ candidates give $\epsilon_j=1$ to the largest fractional remainders; the other values are zero. Equal remainders are ordered by recipient index.

Each adjustment round generates proposals in the following order:
\begin{enumerate}
 \item \textit{Reallocation.} Apply $\operatorname{Alloc}(\mathbf w;N_{\rm cand},8)$ to the current patches. A changed allocation gives one proposal with the geometry and total budget retained.
 \item \textit{Corner refinement.} Inspect the four highest-priority patches. For each inspected patch carrying at least 24 candidates, generate at most one refinement proposal using the corner search below. Each proposal replaces one parent by three rectangles and redistributes its candidates among them \cite{xie2025residual}.
 \item \textit{Augmentation.} Increase the budget by
 \begin{equation}
 \Delta N=\min\!\left\{N_{\max}-N_{\rm cand},\,
 \max\!\left(32,32\left\lceil\frac{0.25N_{\rm cand}}{32}\right\rceil\right)\right\}.
 \tag{4.11}\label{eq:budget-augmentation}
 \end{equation}
 Distribute these additions using $\operatorname{Alloc}(\mathbf w;\Delta N,0)$ and add them to the current counts.
\end{enumerate}

For a parent $P$ with index width $W$ and height $H$, the corner widths are the distinct values in $\{4,\lfloor fW+1/2\rfloor:f\in\mathcal A\}$ between 4 and $\lfloor W/2\rfloor$. 
Heights are constructed in the same way, with $\mathcal A=\{1/8,1/4,3/8,1/2\}$. 
All four corners and both rectangular decompositions of the remaining region are enumerated. 
Every child must contain at least 64 active cells, satisfy the maximum physical aspect ratio of 8, and have connected active cells.

Within the parent, let $v_i=\|\mathbf g_i-\overline{\mathbf g}_P\|_2^2$. The corner demand is
\begin{equation}
 \widetilde\omega_i=
 \frac{e_i}{\sum_{k\in\mathcal I(P)}e_k}
 +0.1\frac{v_i}{\sum_{k\in\mathcal I(P)}v_k}
 +\frac{0.1}{|\mathcal I(P)|},\qquad
 \omega_i=\frac{\widetilde\omega_i}{\sum_{k\in\mathcal I(P)}\widetilde\omega_k}.
 \tag{4.12}\label{eq:corner-demand}
\end{equation}
Each normalized energy or parameter term is included when its denominator is positive. 
A corner rectangle $C$ is ranked by decreasing excess demand $\sum_{i\in\mathcal I(C)}\omega_i-|\mathcal I(C)|/|\mathcal I(P)|$. 
Ties are resolved by larger reduction of $J_{\rm par}$ over the three children, fewer corner cells, and then corner, width, height, and remainder orientation. 
The corner order is upper left, upper right, lower left, lower right. The two orientations first place the smaller remainder in the corner's column or its row, respectively. 
The first geometrically feasible option with connected children is selected.

The parent budget is allocated to the three children with minimum 8 and weights $E_t/\sum_{k=1}^3E_k+0.1n_t/\sum_{k=1}^3n_k$, using the cell-count term when the total energy is zero. 
Raw candidate features are retained on unchanged subdomains. 
Following refinement, candidates on the child subdomains are reconstructed using the shared branch and trunk networks, updated local parameter samples and local coordinates.

Each proposal is projected, compressed, and solved at the same saturation. Conservation and linear stationarity are checked before acceptance. Layers 31 and 33--35 use
\begin{equation}
 \widehat\eta_E\leq(1-10^{-3})\eta_E,
 \qquad
 \widehat\eta_0\leq(1+10^{-8})\eta_0.
 \tag{4.13}\label{eq:monotonic-acceptance}
\end{equation}
Among eligible proposals, the first one attaining the smallest energy defect below the current value is selected. Augmentation is skipped when an eligible reallocation or refinement proposal has been found.

Layer 32 uses the quality-recovery policy. Define the feasible set
\begin{equation}
 \mathcal Q=\{(\eta_E,\eta_0):0\leq\eta_E\leq0.02,\ 0\leq\eta_0\leq0.05\}.
 \tag{4.14}\label{eq:quality-feasible-set}
\end{equation}
A proposal is eligible when it moves the current indicator pair from outside $\mathcal Q$ into $\mathcal Q$, or when it satisfies Eq.~\eqref{eq:monotonic-acceptance}. Both current and trial indicators must be finite and nonnegative. Eligible proposals in $\mathcal Q$ rank first; proposals with the same feasibility status are ordered by energy defect and then ordinary defect, retaining the first proposal on a complete tie. Augmentation is skipped once the best eligible proposal belongs to $\mathcal Q$.

The two online policies share trigger thresholds $(0.02,0.05)$, adjustment targets $(0.018,0.045)$, and a maximum of 12 rounds per invocation. Each round commits its selected space and pressure--flux state. The policy is denoted by $\pi$ in Algorithm~\ref{alg:space-adaptation}. Layer 32 uses $N_{\max}=10000$; the other layers use $N_{\max}=8192$.

\begin{figure}[htbp]
    \centering
    \includegraphics[width=0.7\linewidth,height=0.78\textheight,keepaspectratio]{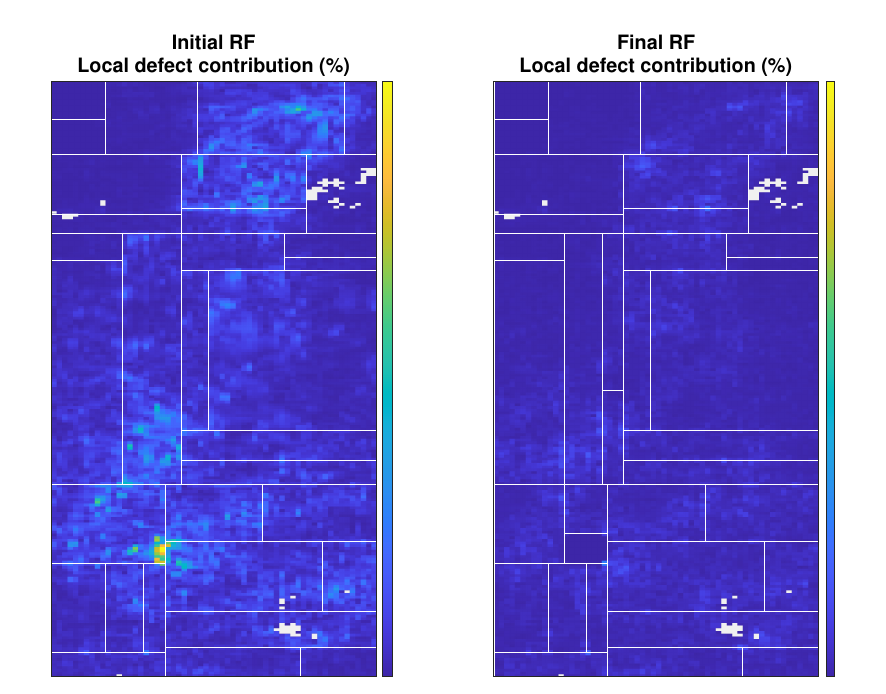}
    \caption{Normalized cellwise constitutive-defect contributions $\rho_i$ from Eq.~\eqref{eq:local-defect-colour} before and after spatial adaptation (SPE10 Layer 31, PVI=0.15). Left: initial space. Right: final accepted space. Both panels use the same color limits.}
    \label{fig:layer31_defect_comparison}
\end{figure}

The spatial adjustment terminates when both defects reach their targets, when no acceptable candidate exists, or when the maximum number of adjustment rounds is reached, as summarized in Algorithm~\ref{alg:space-adaptation}. Figure~\ref{fig:layer31_defect_comparison} illustrates the local constitutive defect contributions before and after adaptation. Throughout the process, the saturation and the underlying finite volume grid are held fixed, and the basis, pressure, and flux corresponding to the final accepted space are retained.

\subsection{Online Adaptation within IMPES}
\begin{algorithm}[H]
\caption{Online adaptive random-feature IMPES}
\label{alg:online-adaptive-impes}
\begin{algorithmic}[1]
\STATE \textbf{Input:} Initial saturation $\mathbf S_w^0$,
initial space $\mathcal S^0$, final time $T$,
pressure and output times, CFL factor,
and adaptation settings.
\STATE \textbf{Output:} Solution and accepted-space histories.

\STATE \textbf{Step 1.} Set $t\leftarrow0$,
$\mathbf S_w\leftarrow\mathbf S_w^0$,
and $\mathcal S\leftarrow\mathcal S^0$.

\STATE \textbf{Step 2.} Repeat:
\STATE \quad Update mobilities and face conductances
from $\mathbf S_w$.
\STATE \quad Solve pressure and conservative flux
in $\mathcal S$; check conservation and stationarity.
\STATE \quad Evaluate $\eta_E,\eta_0$.
\STATE \quad If either trigger threshold is exceeded
or an indicator is nonfinite:
\STATE \quad\quad Apply
Algorithm~\ref{alg:space-adaptation}
at fixed $\mathbf S_w$;
retain the accepted space, basis, and solution.
\STATE \quad If the post-update indicators are nonfinite
or exceed the trigger thresholds, terminate with failure.
\STATE \quad Record diagnostics and save requested outputs.
\STATE \quad If $t\geq T$, stop.
\STATE \quad Set $t_{\mathrm{end}}$ to the earliest
of the next pressure time, next output time, and $T$.
\STATE \quad Freeze the accepted total flux
and advance $\mathbf S_w$ to $t_{\mathrm{end}}$
using the explicit saturation update of Algorithm~\ref{alg:impes}.
\STATE \quad Set $t\leftarrow t_{\mathrm{end}}$
and retain $\mathcal S$ for the next pressure stage.

\STATE \textbf{Step 3.} Return the saved histories.
\end{algorithmic}
\end{algorithm}

At each pressure update time $t^n$, the random feature space accepted in the previous stage is inherited, and the mobilities and  face transmissibilities are updated according to $\mathbf{S}_w^n$, so as to solve for the pressure and conservative flux. 
When either constitutive defect exceeds its corresponding trigger threshold $\eta_E>\eta_E^{\text{trig}}$ or $\eta_0>\eta_0^{\text{trig}}$, we apply Algorithm~\ref{alg:space-adaptation} to adjust the approximation space. 
Triggered updates pursue targets $(0.018,0.045)$; the accepted pressure--flux state is checked against the trigger thresholds $(0.02,0.05)$ before transport.

During the spatial adjustment, $\mathbf{S}_w^n$ is fixed, pressure and flux are resolved at the same time instant. 
After an update is accepted, the new space and its corresponding solution are retained for the subsequent transport computation. 
The cellwise saturation is retained on the finite-volume grid, and the accepted flux drives the next transport interval. 
If the defects still exceed the trigger thresholds after the adjustment, or nonfinite indicators appear, the computation is terminated and the current saturation is not advanced.

After the quality check is passed, the total flux is fixed within the current pressure interval, and the saturation is advanced using the explicit transport substeps of Section 2.3. 
Upon reaching the next pressure update round, the most recently accepted space is inherited and the above procedure is repeated. 
The pressure and flux are likewise updated at the terminal time. 
The complete workflow is given in Algorithm~\ref{alg:online-adaptive-impes}.

\FloatBarrier
\Needspace{6\baselineskip}
\section{Numerical Experiments}\label{sec:results}
In this section, we describe the empirical results of numerical simulation.

\subsection{Experimental Setup}
\begin{figure}[htbp]
    \centering \includegraphics[width=0.4\linewidth,height=0.78\textheight,keepaspectratio]{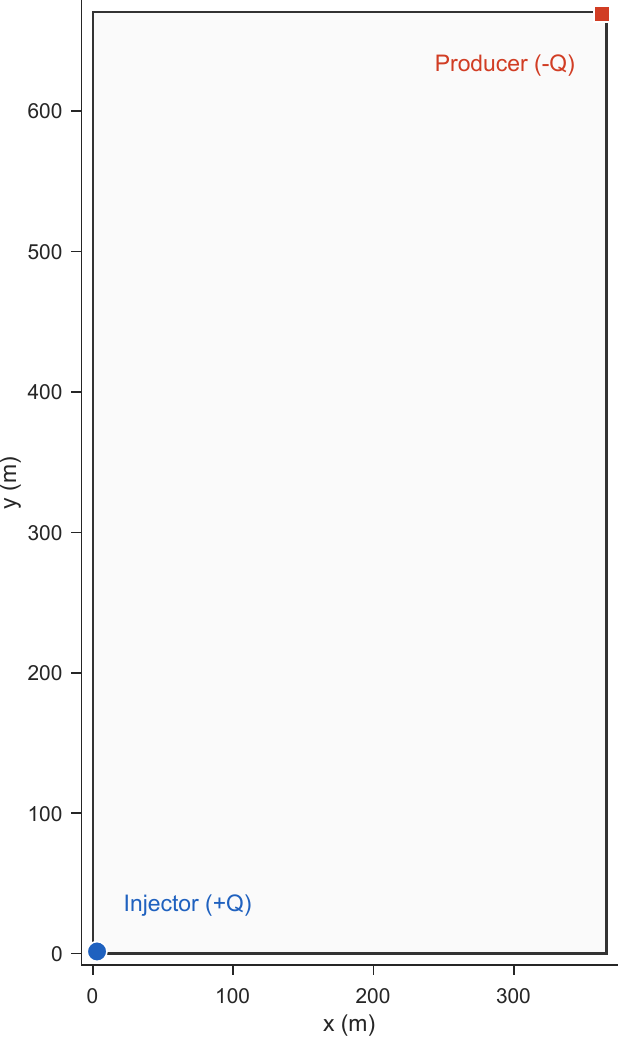}
    \caption{Schematic diagram of the quarter five-spot well case.}
    \label{fig:spe10_quarter_five_spot}
\end{figure}

In our experiment, the permeability and porosity data of SPE10 Model 2 are obtained through the SPE10 module of the \textbf{M}ATLAB \textbf{R}eservoir \textbf{S}imulation \textbf{T}oolbox (MRST) \cite{christie2001tenth,lie2019introduction}, and Layer 31-35 (called "Tarbert") are selected to construct mutually independent two-dimensional two-phase flow test cases \cite{wang2023machine}. 
Among them, Layer 31 serves as the primary experimental subject, while the remaining four layers are used to verify the adaptability of the method to different heterogeneous distributions. 
Each test case employs a quarter five-spot well pattern, with the injection well and the production well located in the control volumes at the lower-left and upper-right corners of the computational domain, respectively, as shown in Figure~\ref{fig:spe10_quarter_five_spot}. 
The computation is performed only on the active flow control volumes, and interlayer flow is not considered.

Pure water was injected at a constant rate through the injection well, and a mixture is produced at the same rate through the production well. 
The wells are represented by integral source or sink terms over the control volumes. 
No-flow conditions are imposed on the outer boundary. Time marching uses IMPES, and time is expressed in injected pore volumes (PVI). 
The fixed-saturation experiments are taken from the TPFA reference trajectory. 
The relevant parameters are listed in Table~\ref{tab:params}.

\begin{table}[H]
\centering
\caption{Main physical parameters and temporal advancement settings.}
\label{tab:params}
\small\setlength{\tabcolsep}{4pt}
\begin{tabular}{>{\centering\arraybackslash}p{0.22\textwidth}
                >{\centering\arraybackslash}p{0.21\textwidth}
                >{\centering\arraybackslash}p{0.22\textwidth}
                >{\centering\arraybackslash}p{0.21\textwidth}}
\toprule
\textbf{Parameter} & \textbf{Value} & \textbf{Parameter} & \textbf{Value} \\
\hline
Computational domain size & \(365.76\times670.56\ \mathrm{m}^2\) & Layer thickness & \(0.6096\ \mathrm{m}\) \\
\midrule
Cartesian grid & \(60\times220\) & Injection/production rate & \(\pm~5000\ \mathrm{bbl/day}\) \\
\midrule
Water/oil viscosity & \(1/5\ \mathrm{mPa\cdot s}\) & Connate water/residual oil saturation & \(0.2/0.2\) \\
\midrule
Water/oil Corey exponents & \(2/2\) & Initial water saturation & \(0.2\) \\
\midrule
Fixed-saturation reference state & PVI = \(0.15\) & Terminal time & PVI = \(0.30\) \\
\midrule
Pressure update interval & \(\Delta\mathrm{PVI}=6.25\times10^{-5}\) & CFL safety factor & \(0.025\) \\
\bottomrule
\end{tabular}
\end{table}

The four random-feature methods are \texttt{Ours}, \texttt{Global-Static-8192}, \texttt{PA-Static-1024}, and \texttt{PA-Static-8192}, with TPFA serving as the numerical reference. 
\texttt{PA-Static-1024} shares the initial partition and candidate allocation with Ours but retains both throughout the temporal advancement. 
\texttt{PA-Static-8192} retains the same initial geometry but assigns 256 candidates to each of the 32 subdomains. 
\texttt{Global-Static-8192} constructs 8192 candidates on one domain-wide support region. The static methods freeze their geometry and candidates throughout IMPES, while recomputing the linear output coefficients at every pressure stage. The suffix 8192 specifies the raw candidate count $N_{\text{cand}}$; compression determines the retained dimension $r$.

Table~\ref{tab:hyperparams} gives the network and online-adaptation settings. 
\texttt{Ours} starts from the same 32-patch, 1024-candidate space as \texttt{PA-Static-1024}, and updates its geometry and candidate counts during IMPES. \texttt{PA-Static-8192} assigns 256 candidates to each initial patch, while \texttt{Global-Static-8192} uses one domain-wide sensor set and coordinate normalization. Layer 32 uses the quality-recovery policy and cap 10000; Layers 31 and 33--35 use monotonic improvement and cap 8192. The fixed-saturation control compares allocation and geometry at 3968 candidates. Parameter descriptor weights follow Eq.~(4.1); priority weights follow Eq.~\eqref{eq:proposal-priority}.

\begin{table}[H]
\centering
\caption{Random-feature architecture, online-adaptation settings, and configurations of the four methods.}
\label{tab:hyperparams}
\begingroup\small
\setlength{\tabcolsep}{4pt}
\renewcommand{\arraystretch}{1.0}
\begin{tabular}{>{\raggedright\arraybackslash}p{0.46\textwidth}
                >{\raggedright\arraybackslash}p{0.46\textwidth}}
\toprule
Setting & Value \\
\midrule
Branch inputs; trunk inputs & $k_x,k_y,\phi$; $x,y$ \\
Branch sensors per support region & $8\times8$ \\
Branch/trunk hidden-layer widths & $(64,64)$ for each network \\
Activation; random seed & $\tanh$; $31$ \\
Fusion coefficient; cyclic scales & $\alpha=1$; $(1,2,3)$ \\
Hidden biases; fusion biases & $\mathcal N(0,0.2^2)$; $\mathcal U[-1,1]$ \\
Branch normalization source & Active cells of Layer 31 \\
Relative compression tolerance & $10^{-10}$ \\
LSQR tolerance; iteration limit & $10^{-12}$; $200$ \\
LSQR optimality tolerance & $10^{-10}$ \\
Parameter descriptor weights & $(0.4,0.4,0.15,0.05)$ \\
Priority-score weights & $(1,0.1,0.1,0.1)$ \\
Minimum candidates per subdomain (Ours) & $8$ \\
Trigger thresholds $(\eta_E,\eta_0)$ (Ours) & $(0.02,0.05)$ \\
Adjustment targets $(\eta_E,\eta_0)$ (Ours) & $(0.018,0.045)$ \\
Maximum adjustment rounds per invocation & $12$ \\
Growth fraction; rounding unit & $0.25$; $32$ candidates \\
Minimum relative improvement; ordinary slack & $10^{-3}$; $10^{-8}$ \\
Minimum side; active cells per child & $4$ cells; $64$ \\
Maximum physical aspect ratio & $8$ \\
Parents searched; corner fractions & $4$; $(1/8,1/4,3/8,1/2)$ \\
\bottomrule
\end{tabular}

\par\vspace{7pt}

\begin{tabular}{>{\raggedright\arraybackslash}p{0.26\textwidth}
                >{\raggedright\arraybackslash}p{0.24\textwidth}
                >{\centering\arraybackslash}p{0.14\textwidth}
                >{\centering\arraybackslash}p{0.12\textwidth}
                >{\centering\arraybackslash}p{0.10\textwidth}}
\toprule
Method & Initial partition & Initial $N_{\rm cand}$ & Cap & Updates \\
\midrule
\texttt{Ours} & 32 parameter-aware & 1024 & $8192^{a}$ & Yes \\
\texttt{Global-Static-8192} & One global region & 8192 & 8192 & No \\
\texttt{PA-Static-1024} & 32 parameter-aware & 1024 & 1024 & No \\
\texttt{PA-Static-8192} & 32 parameter-aware & 8192 & 8192 & No \\
\bottomrule
\end{tabular}

\par\vspace{3pt}
\begin{minipage}{0.98\linewidth}\footnotesize
\texttt{PA} denotes parameter-aware initialization. \texttt{Ours} and \texttt{PA-Static-1024} start with 32 candidates per subdomain; \texttt{PA-Static-8192} uses 256. `Updates' includes geometric refinement, candidate redistribution, and augmentation. The static methods retain fixed spatial configurations while recomputing the output coefficients at each pressure stage. The Global method uses one $8\times8$ sensor set and domain-wide trunk coordinates; the partitioned methods use sensors and coordinates local to each subdomain.
$^{a}$Layer 32 uses a cap of 10000 and the quality-recovery policy; Layers 31 and 33--35 use a cap of 8192 and the monotonic-improvement policy. The quality-recovery acceptance and ranking rules are defined in Section~\ref{sec:ada_partition}.
\end{minipage}
\endgroup
\end{table}

Accuracy is evaluated against TPFA at common PVI values. 
The pressure uses a common pore-volume-weighted zero-mean gauge. 
Let $\mathbf v^\star$ denote the TPFA reference vector and $\mathbf v$ the corresponding random-feature result. 
The relative Euclidean errors are
\begin{equation}
E_v=\frac{\|\mathbf v-\mathbf v^\star\|_2}{\|\mathbf v^\star\|_2},
\qquad v\in\{p,q,S\}, \tag{5.1}
\end{equation}
where $q$ denotes total flux on the interior faces and $S$ denotes water saturation on the active control volumes. 
These errors are reported as percentages. 
The pore-volume-weighted saturation RMSE is
\begin{equation}
R_{S,\mathrm{PV}}=\left[\frac{\sum_i\mathrm{PV}_i(S_{w,i}-S_{w,i}^\star)^2}{\sum_i\mathrm{PV}_i}\right]^{1/2}, \tag{5.2}
\end{equation}
where $\mathrm{PV}_i$ is the pore volume of active control volume $i$. 
This RMSE has saturation units and is displayed in units of $10^{-3}$. 
The energy-weighted relative flux error is additionally used in the fixed-saturation control. 
Water cut, oil recovery, and breakthrough PVI assess the production response. 
Discrete mass balance, cumulative phase balances, subdomain counts, candidate counts, and compressed ranks are also checked or recorded. 
Constitutive defects drive spatial adjustment; the TPFA-relative metrics quantify solution accuracy. 
Results are saved at PVI intervals of 0.01; maxima over these 31 saved states are reported in Appendix~\ref{app:comparison-details}. 
All computations use MATLAB R2021a.

\FloatBarrier
\Needspace{6\baselineskip}
\subsection{Evolution of the Adaptive Approximation Space}

Under Layer 31 as an example, we test the spatial adjustment of the proposed method at fixed saturation, as well as the online spatial evolution during IMPES temporal advancement. 
\texttt{PA-Static-1024} and \texttt{Ours} adopt the same initial space, consisting of 32 parameter-aware rectangular subdomains with 32 candidates per subdomain. 
\texttt{PA-Static-1024} keeps this space unchanged throughout, whereas Ours adjusts the subdomain geometry and candidate allocation according to the constitutive defect.

\begin{figure}[htbp]
    \centering
    \includegraphics[width=1.0\linewidth,height=0.78\textheight,keepaspectratio]{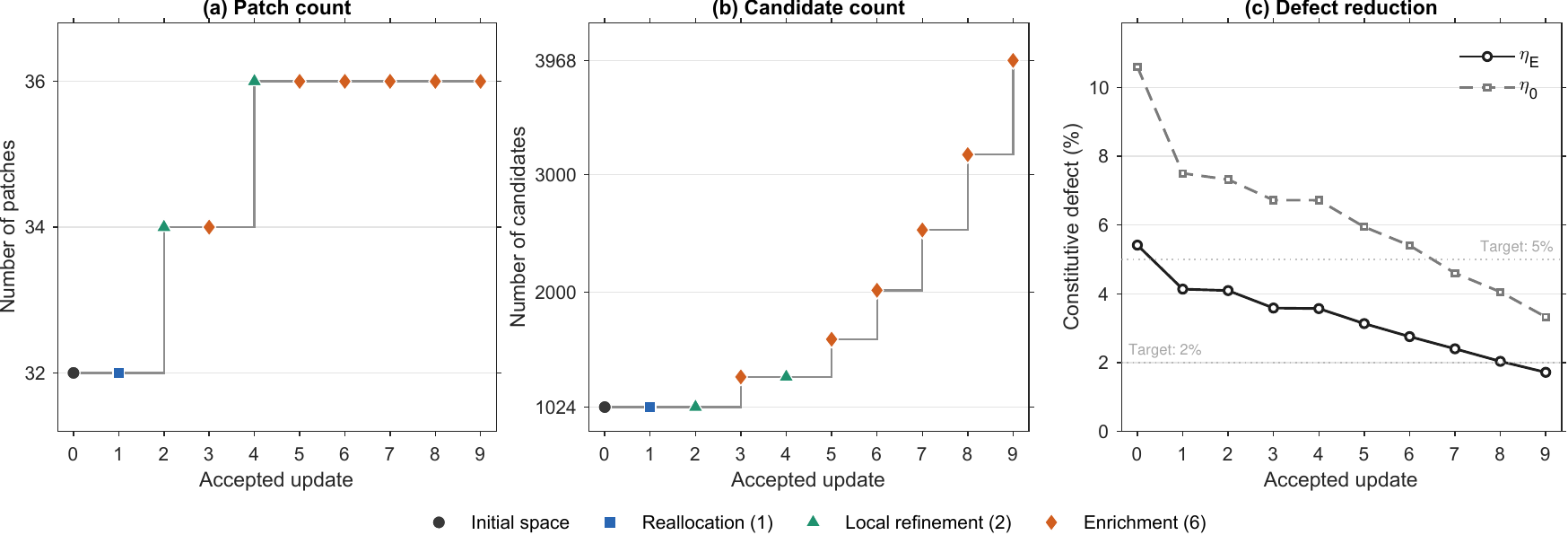}
    \caption{Fixed-saturation space adaptation for SPE10 Layer 31 at PVI=0.15: patch count, total candidate count, and constitutive defects versus accepted update.}
    \label{fig:layer31_adaptation_history}
\end{figure}

Firstly, we fixed the saturation along the TPFA reference at PVI=0.15, and applied the initial space directly to the non-uniform flow state. 
As shown in Figure~\ref{fig:layer31_adaptation_history}, the spatial adjustment accepts 9 updates in total, consisting of 1 candidate redistribution, 2 local corner refinements, and 6 candidate augmentations. 
The number of subdomains increases from 32 to 36, and the total number of candidates increases from 1024 to 3968. 
The energy-weighted defect and the ordinary defect decrease from 5.415\% and 10.604\% to 1.714\% and 3.324\%, respectively, reaching the stopping targets of 2\% and 5\%. 
The final space satisfies both fixed-saturation stopping targets.

Table~\ref{tab:equal-budget} compares three spaces with 3968 candidates at the same reference saturation. Reallocation on fixed geometry changes the pressure and flux errors from 0.1559\% and 2.4475\% to 0.0722\% and 2.0038\%. Joint geometry and allocation changes these errors to 0.0745\% and 1.7773\%, respectively. The energy-weighted flux error decreases from 2.1178\% to 1.5472\% and then to 1.3984\%. The retained ranks are 3944, 3781, and 3959.

\begin{table}[H]
\centering
\caption{Equal-budget comparison for SPE10 Layer~31 at fixed reference
saturation, PVI${}=0.15$. Each space uses 3968 candidates. Errors are
relative to TPFA and reported in percent.}
\label{tab:equal-budget}
\small
\setlength{\tabcolsep}{5pt}
\renewcommand{\arraystretch}{1.05}
\begin{tabular}{lrrrr}
\hline
Configuration & Rank & Pressure (\%) & Flux (\%) & Energy flux (\%) \\
\hline
Fixed geometry, uniform allocation  & 3944 & 0.1559 & 2.4475 & 2.1178 \\
Fixed geometry, adaptive allocation & 3781 & 0.0722 & 2.0038 & 1.5472 \\
Joint geometry and allocation       & 3959 & 0.0745 & 1.7773 & 1.3984 \\
\hline
\end{tabular}
\end{table}

\begin{figure}[htbp]
    \centering
    \includegraphics[width=1.0\linewidth,height=0.78\textheight,keepaspectratio]{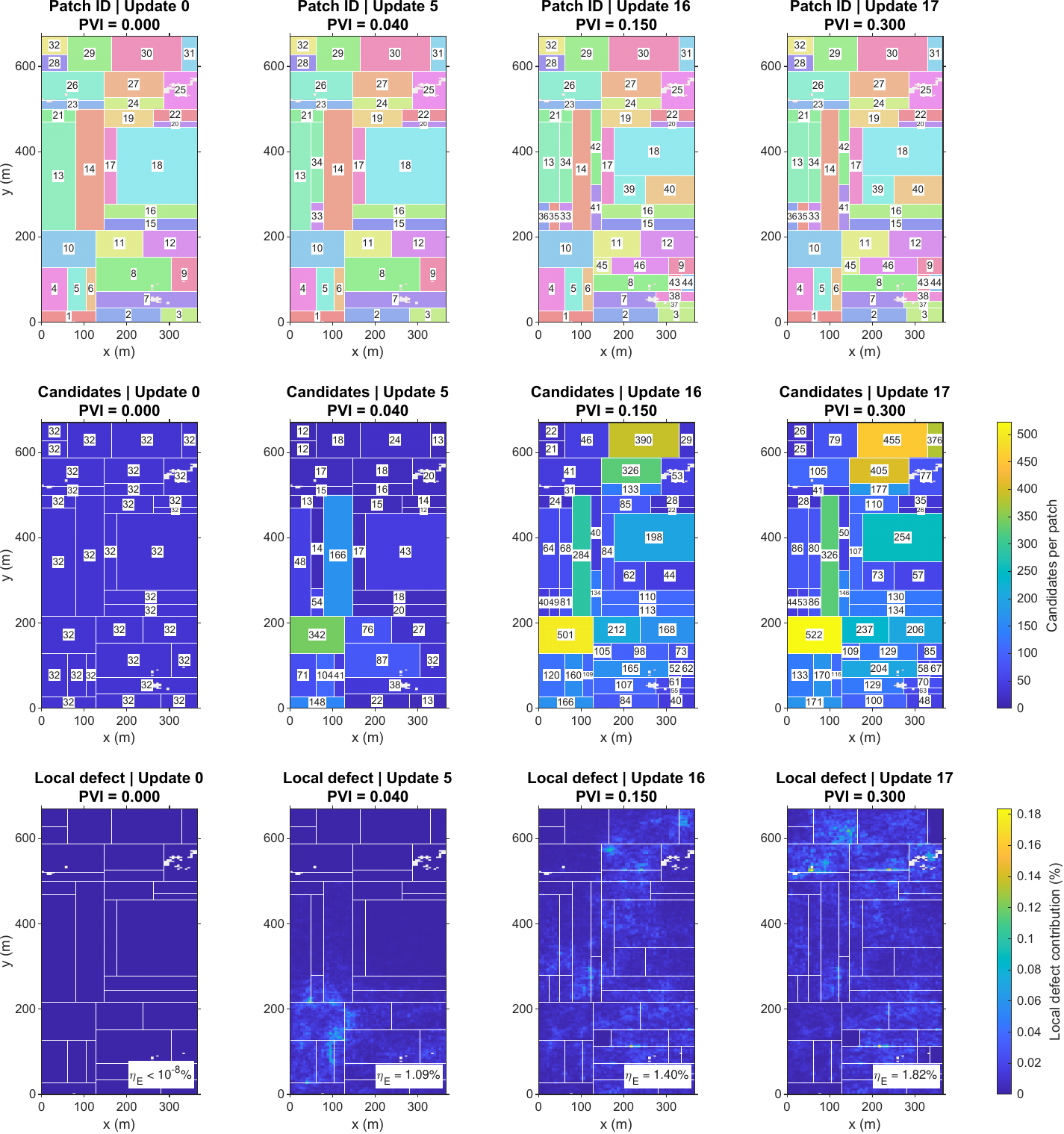}
    \caption{Online space adaptation for SPE10 Layer 31. Rows show patch IDs, candidates per patch, and normalized cellwise defect contributions $\rho_i$ (\%) from Eq.~\eqref{eq:local-defect-colour}. The defect row uses common color limits; its annotations report $100\eta_E$.}
    \label{fig:layer31_online_space_snapshots}
\end{figure}

We further embed the spatial adjustment to IMPES time marching, which can be seen in Figure~\ref{fig:layer31_online_space_snapshots} for the representative snapshots.

The first local refinement occurs at $\operatorname{PVI}\approx0.03881$; by $\operatorname{PVI}=0.04$, 5 updates have been accepted in total, forming 34 subdomains and 1600 candidates. 
Subsequently, the subdomain geometry and the candidate configuration continue to be adjusted; by PVI = 0.15, the number of subdomains increases to 46 and the total number of candidates increases to 4960. 
Thereafter, the subdomain geometry remains unchanged, while the total number of candidates further increases to 6208. 
At the terminal time, the number of candidates per subdomain ranges from 25 to 522, indicating that the resource allocation has deviated appreciably from the initial uniform configuration.

\begin{table}[H]
\centering
\caption{Approximation-space usage of Ours over PVI${}=0$--$0.30$ for
SPE10 Layers~31--35.}
\label{tab:spatial-adjust}
\begingroup
\small
\setlength{\tabcolsep}{5pt}
\renewcommand{\arraystretch}{1.08}
\begin{tabular}{lcrrrr}
\toprule
Layer & $N_p(0)\to N_p(T)$ & $N_{\rm cand}(T)$ & $\overline{N}_{\rm cand}$ & $r(T)$ & $\overline r$ \\
\midrule
31      & $32\to46$ & 6208 & 4050.4 & 5894 & 3869.6 \\
32$^{a}$ & $32\to56$ & 9728 & 6954.8 & 8025 & 5899.0 \\
33      & $32\to44$ & 3968 & 2996.8 & 3797 & 2852.7 \\
34      & $32\to54$ & 7776 & 5552.0 & 6265 & 4587.6 \\
35      & $32\to48$ & 6208 & 4282.7 & 5965 & 4116.6 \\
\bottomrule
\end{tabular}
\endgroup
\par\vspace{3pt}
\begin{minipage}{0.98\linewidth}\footnotesize
$N_p$ is the number of subdomains, $N_{\rm cand}$ the raw candidate count,
and $r$ the retained basis rank. Bars denote PVI-weighted means of the
accepted spaces, using the left endpoint of each pressure interval;
rejected trial spaces are excluded. All runs start with 32 subdomains and
1024 candidates. $^{a}$Layer~32 uses the quality-recovery policy and a cap
of 10000; the other layers use monotonic improvement and a cap of 8192.
Accepted update counts are provided in Table~\ref{tab:accepted-updates}.
\end{minipage}
\end{table}

For Layer 31, 17 spatial adjustments are accepted over nine pressure update times: two candidate redistributions, seven local corner refinements, and eight candidate augmentations. 
Multiple updates can be accepted at the same pressure time, with saturation held fixed. 
Table~\ref{tab:spatial-adjust} extends the space statistics to all five layers, and Table~\ref{tab:accepted-updates} gives the update counts. 
Final candidate counts range from 3968 to 9728, while PVI-weighted mean counts range from approximately 2997 to 6955. 
Layer 32 ends with 9728 candidates under its configured cap of 10000.

\begin{figure}[htbp]
    \centering
    \includegraphics[width=1.0\linewidth,height=0.78\textheight,keepaspectratio]{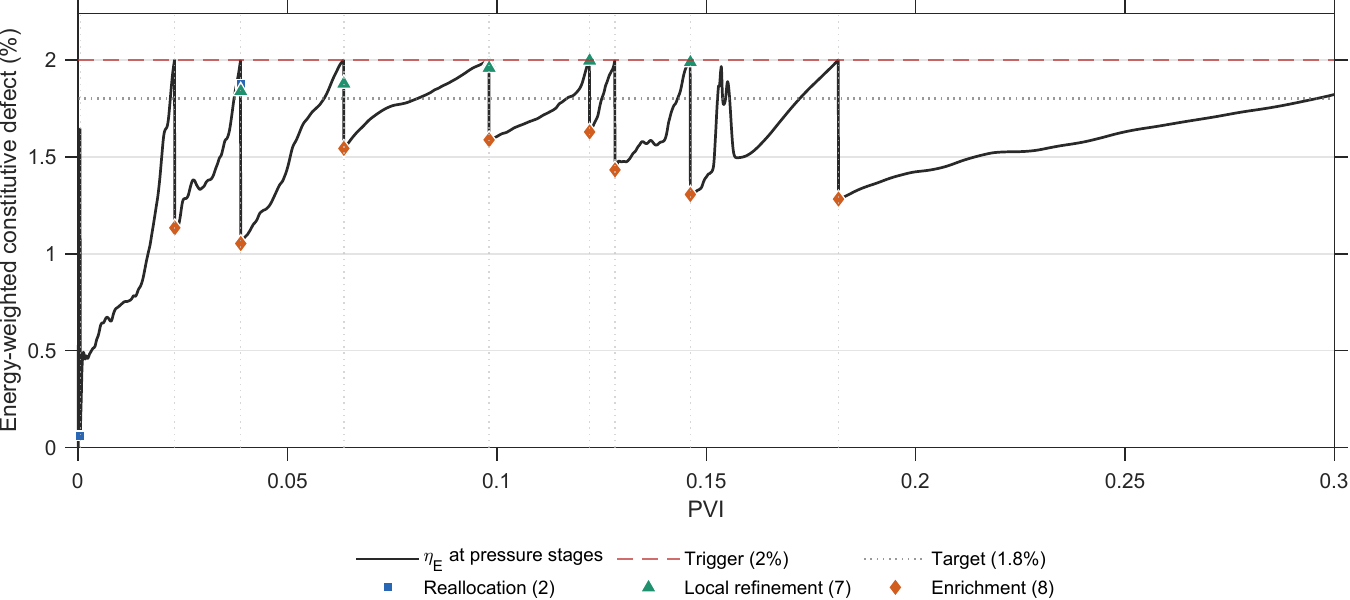}
    \caption{Energy-weighted constitutive defect during online IMPES for SPE10 Layer 31, with adaptation events and trigger and target thresholds.}
    \label{fig:layer31_online_energy_defect}
\end{figure}

Figure~\ref{fig:layer31_online_energy_defect} shows the energy-weighted defect during online IMPES. 
The initially uniform saturation gives a lifting flux consistent with the initial pressure problem. 
The defect grows as the mobility distribution evolves and falls after accepted updates. 
At the terminal time, $\eta_E=1.822\%$. 
Triggered updates use the targets in Table~\ref{tab:hyperparams}; pressure-stage acceptance uses the trigger thresholds.

\FloatBarrier
\Needspace{6\baselineskip}
\subsection{Two-phase Flow Simulation}
\begin{figure}[htbp]
    \centering
    \includegraphics[width=0.6\linewidth,height=0.78\textheight,keepaspectratio]{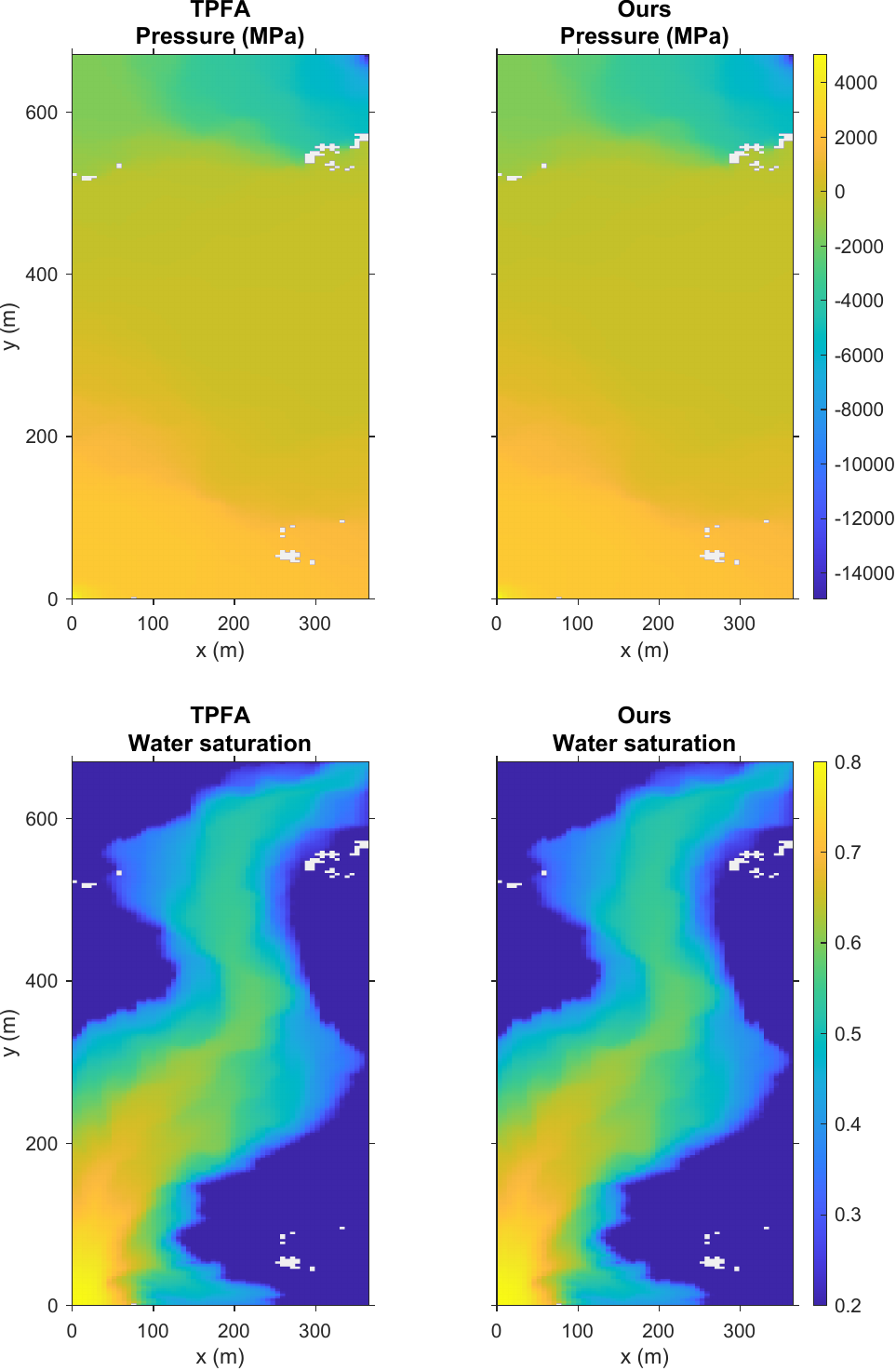}
    \caption{Pressure and saturation solutions of SPE10 Layer 31 at PVI=0.30, compared with TPFA reference.}
    \label{fig:layer31_solution_fields}
\end{figure}

\begin{figure}[htbp]
    \centering
    \includegraphics[width=0.7\linewidth,height=0.78\textheight,keepaspectratio]{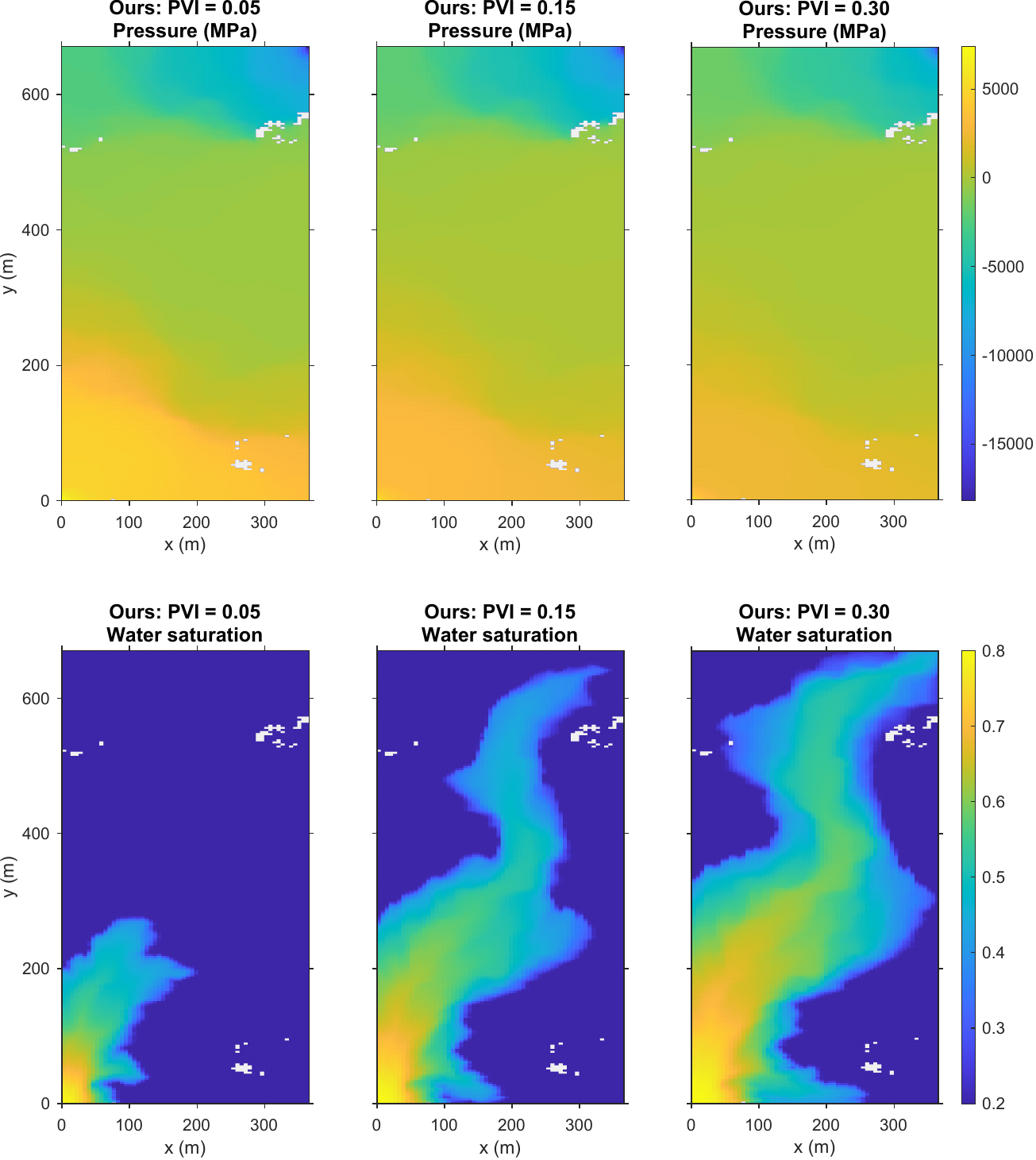}
    \caption{Pressure and saturation snapshots of Ours (SPE10 Layer 31) at PVI=0.05, 0.15 and 0.30.}
    \label{fig:layer31_solution_snapshots}
\end{figure}

This subsection tests whether spatial adaptation can accurately simulate the evolution of the pressure, flux and saturation, and whether such simulation is reflected in the production response. 
Figure~\ref{fig:layer31_solution_fields} compares the TPFA reference solution and Ours for Layer 31 at PVI=0.30. 
Figure~\ref{fig:layer31_solution_snapshots} further shows the evolution of the pressure and saturation over time, in which the water phase exhibits pronounced nonuniform advancement and gradually expands its swept region.

\begin{figure}[htbp]
    \centering
    \includegraphics[width=1.0\linewidth,height=0.78\textheight,keepaspectratio]{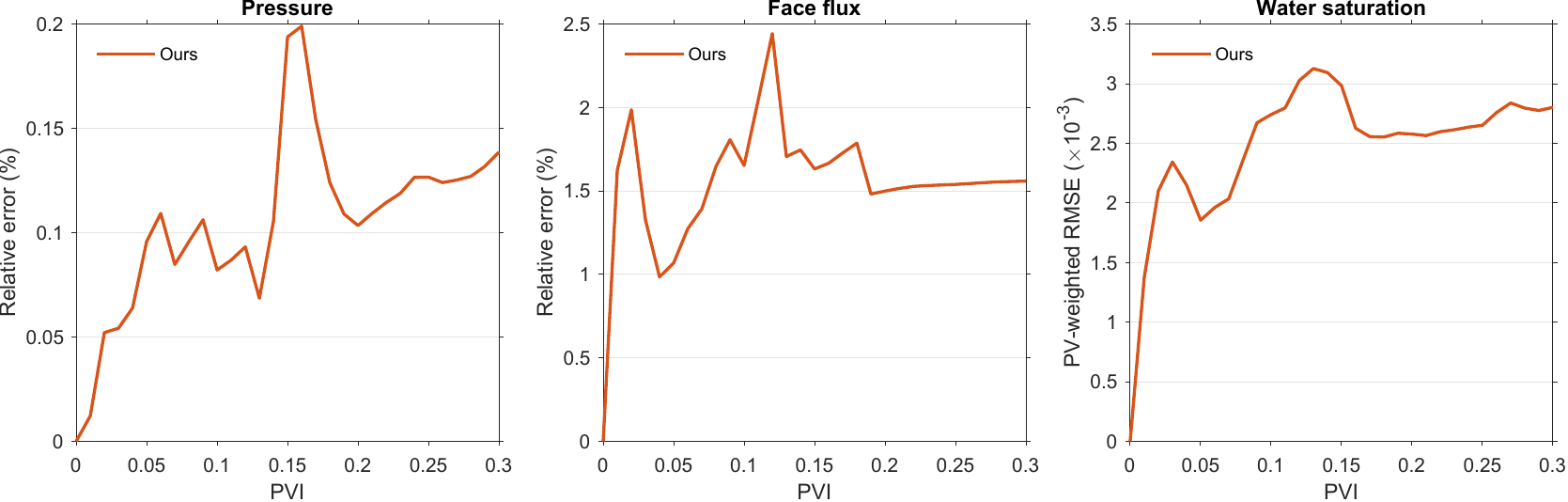}
    \caption{Relative pressure and face-flux errors and pore-volume-weighted saturation RMSE of Ours versus PVI for SPE10 Layer 31, using TPFA as the reference.}
    \label{fig:layer31_solution_errors}
\end{figure}

Figure~\ref{fig:layer31_solution_errors} shows the error evolution of Ours relative to TPFA for Layer 31. By PVI=0.30, its relative pressure and face-flux errors are 0.1386\% and 1.5594\%, its relative saturation error is 0.6859\%, and its pore-volume-weighted saturation RMSE is $2.8020\times10^{-3}$. The pressure, flux, and saturation errors vary nonmonotonically with PVI. Table~\ref{tab:terminal-errors} compares all four methods at the terminal time; Table~\ref{tab:saved-state-maxima} additionally reports maxima over the saved trajectory states.

\begin{figure}[htbp]
    \centering
    \includegraphics[width=1.0\linewidth,height=0.78\textheight,keepaspectratio]{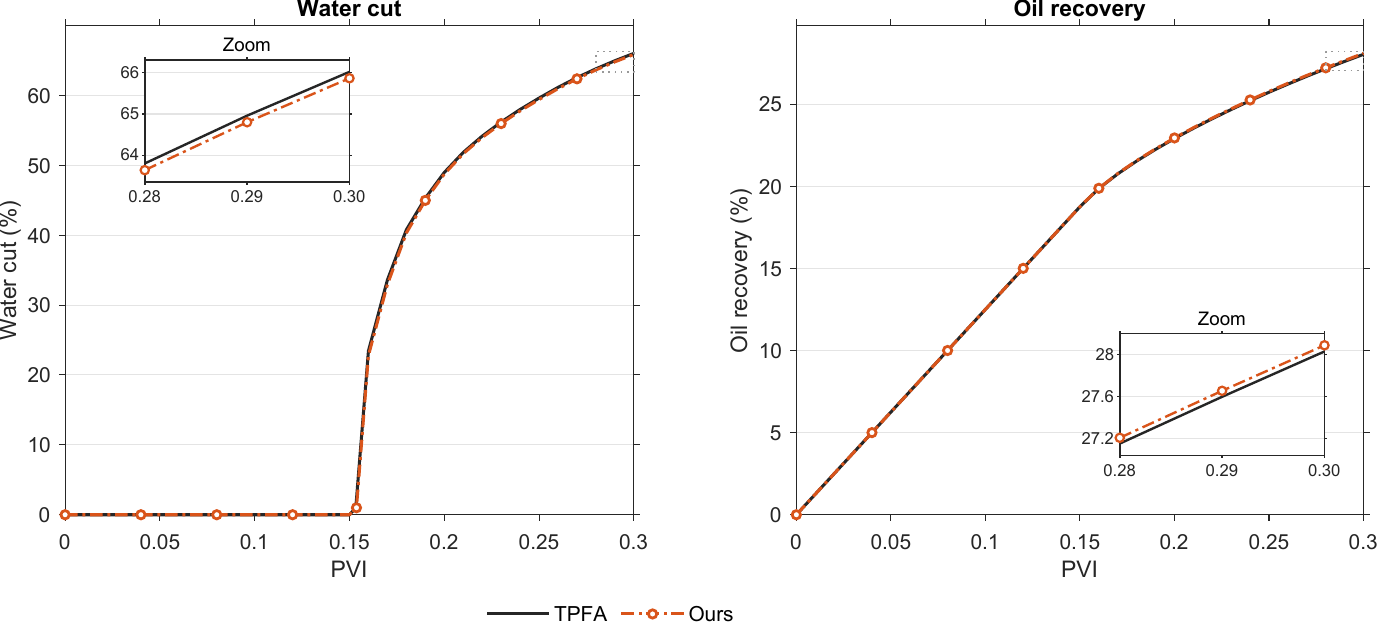}
    \caption{Water-cut and oil-recovery responses for SPE10 Layer 31, comparing TPFA and Ours. Insets show the terminal PVI interval.}
    \label{fig:layer31_production_response}
\end{figure}

Figure~\ref{fig:layer31_production_response} compares the water cut and oil recovery of TPFA and Ours for Layer 31. Their breakthrough PVIs are 0.153327 and 0.153692, respectively. 
Breakthrough is defined by the first crossing of a produced water cut of 1\%, located by linear interpolation within the crossing transport substep. 
Table~\ref{tab:production} compares the four methods across all five layers, with TPFA reference values in Table~\ref{tab:tpfa-production}. 
\texttt{Ours} has smaller terminal water-cut and recovery errors than both \texttt{PA-Static-1024} and \texttt{Global-Static-8192} in all five layers; its largest errors are 0.2406 and 0.0588 percentage points, respectively. 
Compared with \texttt{PA-Static-8192}, Ours has smaller errors in both production quantities in Layer 34 and a smaller recovery error in Layer 32, while \texttt{PA-Static-8192} has smaller terminal water-cut and recovery errors in Layers 31, 33, and 35. 

\begin{table}[H]
\centering
\caption{Terminal solution errors of the four methods at PVI${}=0.30$,
relative to TPFA on the same grid.}
\label{tab:terminal-errors}
\begingroup
\small
\setlength{\tabcolsep}{5pt}
\renewcommand{\arraystretch}{1.08}
\begin{tabular}{llrrrr}
\toprule
Layer & Method & $E_p$ (\%) & $E_q$ (\%) & $E_S$ (\%) & $R_{S,\mathrm{PV}}$ ($\times10^{-3}$) \\
\midrule
31 & Ours & 0.1386 & \textbf{1.5594} & 0.6859 & 2.8020 \\
   & Global-Static-8192 & 0.9452 & 4.5038 & 2.4547 & 9.8844 \\
   & PA-Static-1024 & 0.8634 & 5.1907 & 2.4116 & 9.8864 \\
   & PA-Static-8192 & \textbf{0.1260} & 1.6531 & \textbf{0.4749} & \textbf{1.9606} \\
\midrule
32 & Ours & \textbf{0.0447} & \textbf{1.2641} & \textbf{0.3641} & \textbf{1.7456} \\
   & Global-Static-8192 & 1.1475 & 4.1213 & 2.3374 & 10.6127 \\
   & PA-Static-1024 & 0.8260 & 4.6786 & 2.4683 & 9.7190 \\
   & PA-Static-8192 & 0.1497 & 1.6336 & 0.3982 & 1.7914 \\
\midrule
33 & Ours & 0.0958 & 1.8200 & 0.6626 & 3.0701 \\
   & Global-Static-8192 & 0.4627 & 3.9381 & 1.4418 & 6.3393 \\
   & PA-Static-1024 & 0.5652 & 4.2382 & 1.4362 & 5.8371 \\
   & PA-Static-8192 & \textbf{0.0807} & \textbf{0.9401} & \textbf{0.2619} & \textbf{1.1086} \\
\midrule
34 & Ours & \textbf{0.0753} & \textbf{1.4203} & \textbf{0.4882} & \textbf{2.3279} \\
   & Global-Static-8192 & 2.1403 & 8.1973 & 4.3426 & 20.0243 \\
   & PA-Static-1024 & 2.1902 & 5.7285 & 3.1137 & 13.8839 \\
   & PA-Static-8192 & 0.3517 & 1.7888 & 0.8051 & 3.5803 \\
\midrule
35 & Ours & \textbf{0.0256} & 1.7848 & 0.5311 & 2.6475 \\
   & Global-Static-8192 & 1.0009 & 7.0741 & 3.0374 & 16.2748 \\
   & PA-Static-1024 & 0.5983 & 5.3456 & 2.5115 & 13.2568 \\
   & PA-Static-8192 & 0.0561 & \textbf{1.4388} & \textbf{0.3673} & \textbf{1.9410} \\
\bottomrule
\end{tabular}
\par\vspace{3pt}
\begin{minipage}{0.98\linewidth}\footnotesize
$E_p$, $E_q$, and $E_S$ are relative Euclidean errors in pressure, total
face flux, and water saturation. $R_{S,\mathrm{PV}}$ is the
pore-volume-weighted saturation RMSE. Bold numbers identify the smallest
error within each layer and column. Method configurations are listed in
Table~\ref{tab:hyperparams}.
\end{minipage}
\endgroup
\end{table}

Table~\ref{tab:terminal-errors} reports the terminal errors for all five layers. 
\texttt{Ours} has lower pressure, flux, and saturation errors than \texttt{PA-Static-1024} and \texttt{Global-Static-8192} in every layer. Against \texttt{PA-Static-8192}, Ours has lower values of all four metrics in Layers 32 and 34. \texttt{PA-Static-8192} has lower values of all four in Layer 33. In Layer 31, \texttt{Ours} has the lower flux error, 1.5594\% versus 1.6531\%. In Layer 35, Ours has the lower pressure error, 0.0256\% versus 0.0561\%; \texttt{PA-Static-8192} has the lower flux and saturation errors.

Appendix~\ref{app:comparison-details} reports maxima over the saved trajectory states. 
\texttt{PA-Static-8192} has lower maxima for all four metrics in Layers 31, 33, and 35. 
\texttt{Ours} has lower maxima for all four in Layer 32 and for pressure and both saturation metrics in Layer 34. 
The Layer 34 flux-error maxima are 1.9212\% for Ours and 1.8143\% for PA-Static-8192.

\begin{table}[H]
\centering
\caption{Breakthrough predictions and terminal production errors of the
four methods over PVI${}=0$--$0.30$.}
\label{tab:production}
\begingroup
\small
\setlength{\tabcolsep}{5pt}
\renewcommand{\arraystretch}{1.08}
\begin{tabular}{llrrr}
\toprule
Layer & Method & Breakthrough PVI & $|\Delta f_w|$ (pp) & $|\Delta R_o|$ (pp) \\
\midrule
31 & Ours & 0.153692 & 0.1544 & 0.0588 \\
   & Global-Static-8192 & 0.153864 & 0.7818 & 0.1767 \\
   & PA-Static-1024 & 0.154747 & 0.7349 & 0.2994 \\
   & PA-Static-8192 & 0.153477 & \textbf{0.1024} & \textbf{0.0290} \\
\midrule
32 & Ours & 0.184700 & 0.0847 & \textbf{0.0242} \\
   & Global-Static-8192 & 0.185804 & 0.3991 & 0.1374 \\
   & PA-Static-1024 & 0.186974 & 0.5064 & 0.2239 \\
   & PA-Static-8192 & 0.184648 & \textbf{0.0806} & 0.0345 \\
\midrule
33 & Ours & 0.194462 & 0.1316 & 0.0325 \\
   & Global-Static-8192 & 0.194776 & 0.2360 & 0.0624 \\
   & PA-Static-1024 & 0.195106 & 0.2129 & 0.0903 \\
   & PA-Static-8192 & 0.194225 & \textbf{0.0219} & \textbf{0.0077} \\
\midrule
34 & Ours & 0.173392 & \textbf{0.1564} & \textbf{0.0479} \\
   & Global-Static-8192 & 0.174266 & 1.1176 & 0.2140 \\
   & PA-Static-1024 & 0.175034 & 1.5663 & 0.3265 \\
   & PA-Static-8192 & 0.173175 & 0.3050 & 0.0524 \\
\midrule
35 & Ours & 0.187485 & 0.2406 & 0.0555 \\
   & Global-Static-8192 & 0.187313 & 2.0312 & 0.2557 \\
   & PA-Static-1024 & 0.188923 & 1.8157 & 0.2963 \\
   & PA-Static-8192 & 0.187271 & \textbf{0.2135} & \textbf{0.0329} \\
\bottomrule
\end{tabular}
\par\vspace{3pt}
\begin{minipage}{0.98\linewidth}\footnotesize
Breakthrough is the first crossing of a produced water cut of 1\%,
located by linear interpolation within the crossing transport substep.
Terminal water-cut and oil-recovery errors are absolute differences from
TPFA in percentage points (pp). Bold numbers identify the smallest
production error within each layer and column. TPFA reference values are
listed in Table~\ref{tab:tpfa-production}. The Ours configurations are
specified in Table~\ref{tab:hyperparams}.
\end{minipage}
\endgroup
\end{table}

Appendix~\ref{app:sensitivity} reports the random-seed and time-discretization tests for Layer 31. 
The three seeds finish with 6208 candidates and 44--48 patches. 
Temporal refinement changes the accepted update path; the appendix also compares the temporal settings on a common fixed space.

\FloatBarrier
\Needspace{6\baselineskip}
\subsection{Discussion}
The initial parameter-aware geometry provides a starting space with 32 patches and 1024 candidates. 
During flow evolution, the constitutive defect supplies the current demand for redistribution, corner refinement, and augmentation. 
In Layer 31, seven accepted corner refinements increase the patch count from 32 to 46. 
The geometry is retained after PVI 0.15, and a subsequent augmentation increases the candidate count from 4960 to 6208. 
These histories show how geometry and candidate counts are adjusted at different stages of the displacement.

Candidate allocation becomes spatially nonuniform: the final Layer 31 patches carry 25--522 candidates. 
The allocation rule combines current defect energy with patch size, parameter dispersion, and sensor-to-cell distances. 
Corner refinement additionally concentrates subdomains around localized demand while redistributing the parent budget. 
Every proposal is evaluated at the current saturation, and the selected space supplies the flux for the following transport interval.

The fixed-saturation control quantifies allocation and geometry changes at a common candidate count. 
The complete trajectories then show how the evolving spaces affect pressure, flux, saturation, and production responses. 
Layer 34 finishes with 7776 candidates and retained rank 6265, compared with 8192 candidates and rank 7073 for PA-Static-8192, and has lower terminal values of all four field-error metrics. 
Layer 32 uses the quality-recovery policy and finishes with 9728 candidates.

Time integration remains a computational limitation of the present framework.
The explicit saturation update is subject to a CFL restriction, with smaller admissible substeps where local fluxes are large relative to pore volumes \cite{lie2019introduction}.
The implementation advances saturation through multiple substeps while holding the total flux fixed between pressure updates.
The pressure update interval must also resolve changes in saturation-dependent mobility.
Repeated transport updates, least-squares flux solves, and pressure recovery accumulate computational cost over the simulation.
Spatial adaptation adds the construction and evaluation of trial spaces at selected pressure stages.
The total computational cost therefore depends on both the approximation-space size and the frequency of temporal updates.

Temporal resolution also affects the evolution of the adaptive space.
In Appendix~\ref{app:sensitivity}, halving the pressure update interval and transport CFL factor changes the accepted spatial-update history.
The maximum saturation difference is 0.3143\% for online adaptation and 0.0278\% on the common fixed space.
These results reveal sensitivity of the adaptive trajectory to the temporal settings.
Further investigation is needed into the interaction between temporal resolution and spatial-update decisions.
Future work will investigate fully implicit pressure--saturation coupling to reduce the number of temporal updates.

\FloatBarrier
\Needspace{6\baselineskip}
\section{Summary}\label{sec:summary}
This paper proposes a two-phase flow computational method that combines a randomized DeepONet architecture with adaptive domain decomposition. 
Random features are used to construct the approximation space for the total face flux, the discrete mass balance is preserved through conservative projection, and the pressure is recovered from the resulting flux. 
This framework is embedded in the IMPES temporal advancement, and local rectangular refinement, candidate redistribution, and candidate augmentation are performed according to the constitutive defect, so that the approximation space adapts as the flow state evolves.

Starting from 32 patches and 1024 candidates, the five adaptive runs finish with 44--56 patches and 3968--9728 candidates. 
At PVI=0.30, the relative pressure errors range from 0.0256\% to 0.1386\%, and the relative face-flux errors from 1.2641\% to 1.8200\%. 
The pore-volume-weighted saturation RMSE ranges from $1.7456\times10^{-3}$ to $3.0701\times10^{-3}$. 
\texttt{Ours} has lower terminal field errors than \texttt{PA-Static-1024} and \texttt{Global-Static-8192} in all five layers. 
Compared with \texttt{PA-Static-8192}, all four terminal metrics are lower for \texttt{Ours} in Layers 32 and 34 and for \texttt{PA-Static-8192} in Layer 33. 
The maximum terminal water-cut and recovery errors of \texttt{Ours} are 0.2406 and 0.0588 percentage points.

Future work will investigate systematic parameter selection and more efficient implementations of the adaptive framework, such as multilevel preconditioners and parallel solves  \cite{zhang2023multilevel}. 
Extensions to fully implicit time integration and three-dimensional multiphase flow, including gravity and capillary effects, will also be considered.

\FloatBarrier

\FloatBarrier
\Needspace{6\baselineskip}
\section*{Acknowledgments}
The research of Peiqi Li is funded by the postgraduate research scholarship of Xi'an Jiaotong-Liverpool University (FOSA2412003).

\section*{Code and Data Availability}
No data was used for the research described in this paper. Code will be made available on request.

\section*{Declaration of Competing Interests}
The authors declare no competing interests.

\FloatBarrier

\appendix
\clearpage
\setcounter{figure}{0}
\setcounter{table}{0}
\renewcommand{\thefigure}{A.\arabic{figure}}
\renewcommand{\thetable}{A.\arabic{table}}
\section{Validation Across SPE10 Layers 32--35}\label{app:layers32_35}

\begin{center}
    \includegraphics[width=0.98\linewidth,height=0.75\textheight,keepaspectratio]{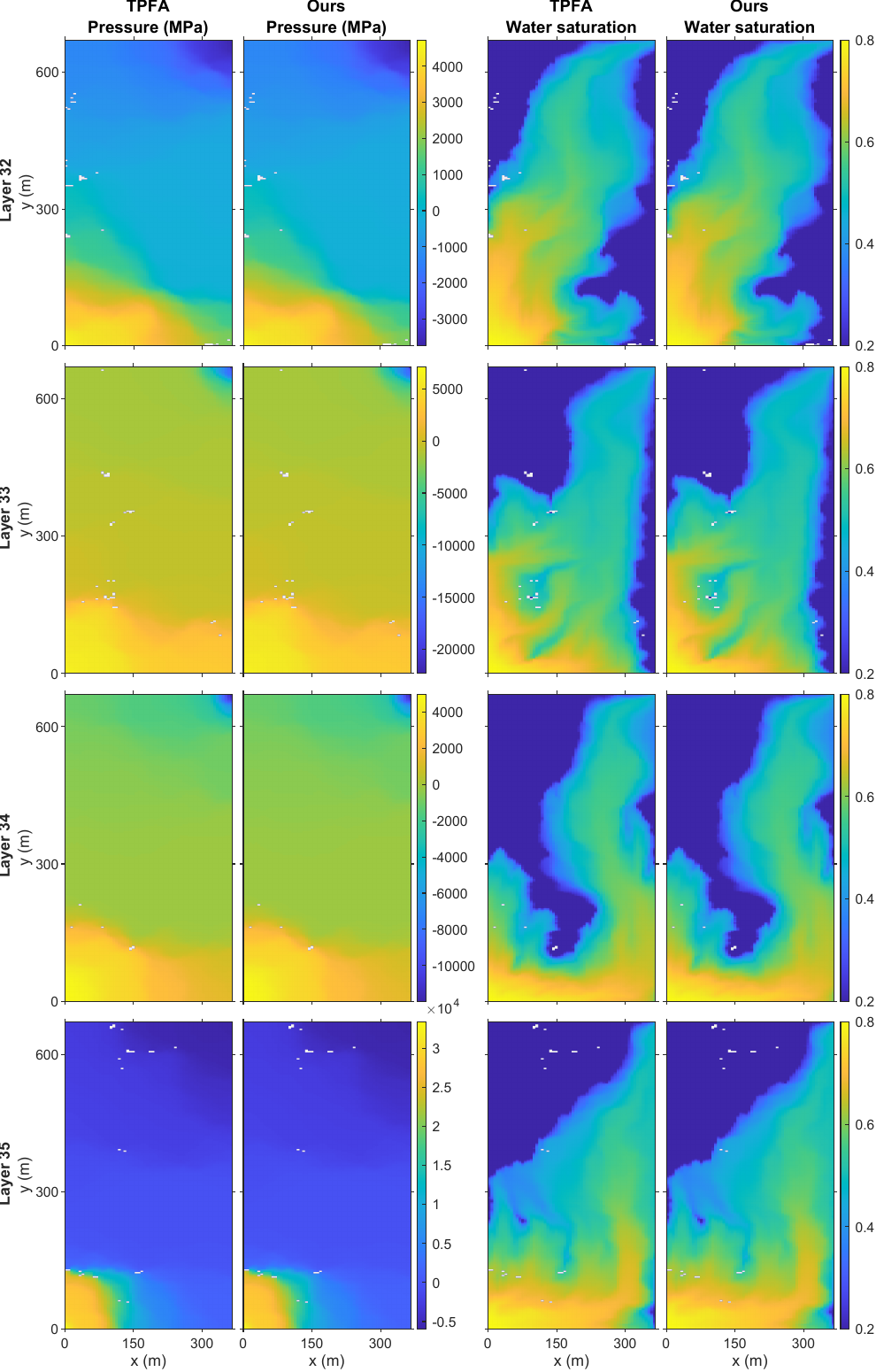}
    \captionof{figure}{Final pressure and water-saturation fields for SPE10 Layers 32--35 at $\mathrm{PVI}=0.30$. Each row corresponds to one layer; the columns show the TPFA pressure, Ours pressure, TPFA water saturation, and Ours water saturation, respectively.}
    \label{fig:app-final-fields}
\end{center}

\begin{figure}[p]
    \centering
    \includegraphics[width=0.50\linewidth]{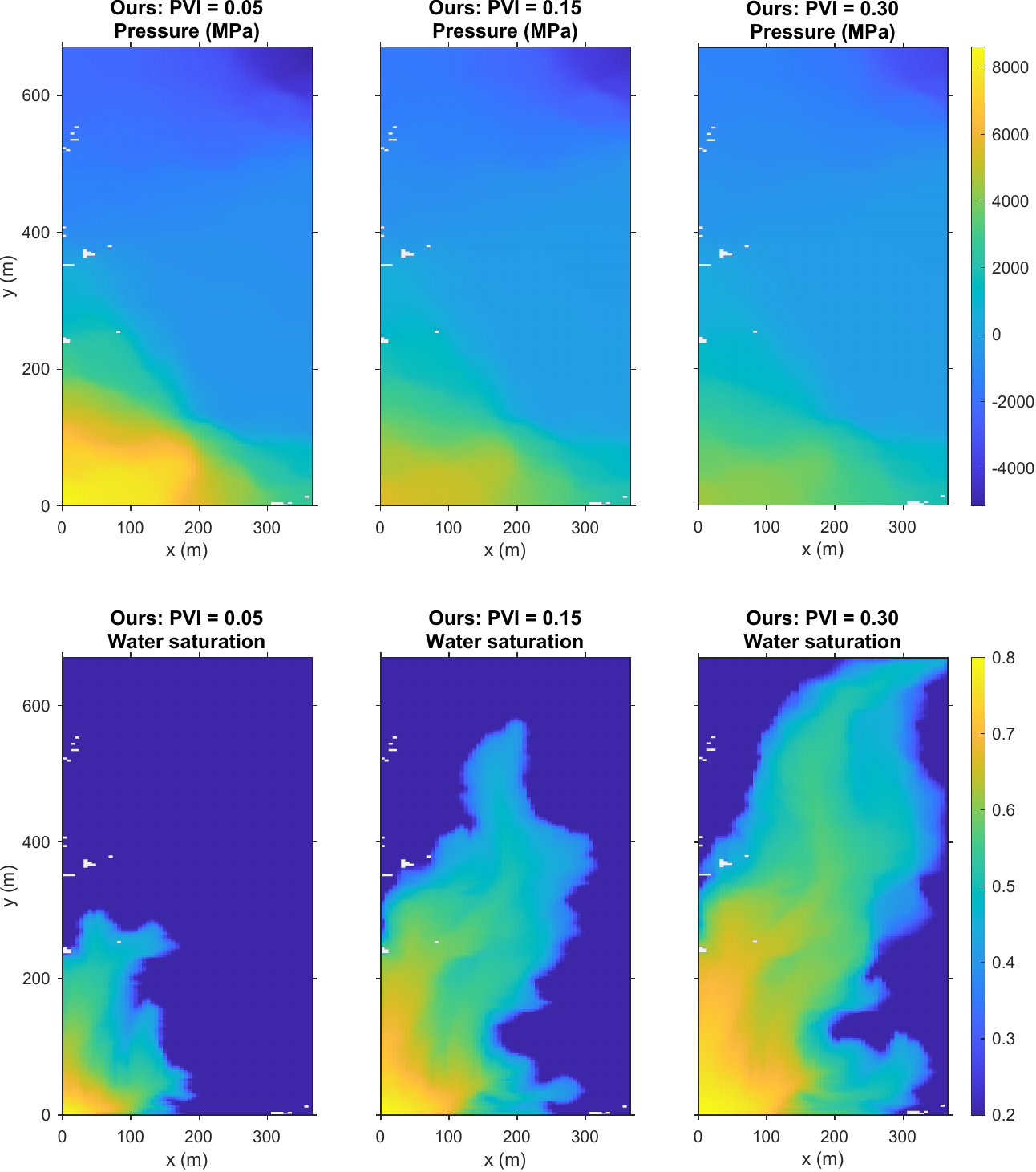}
    \captionof{figure}{Pressure and water-saturation snapshots from Ours for SPE10 Layer 32 at $\mathrm{PVI}=0.05$, $0.15$, and $0.30$.}
    \label{fig:app-layer32-snapshots}
    \par\vspace{0pt}
    \includegraphics[width=0.78\linewidth]{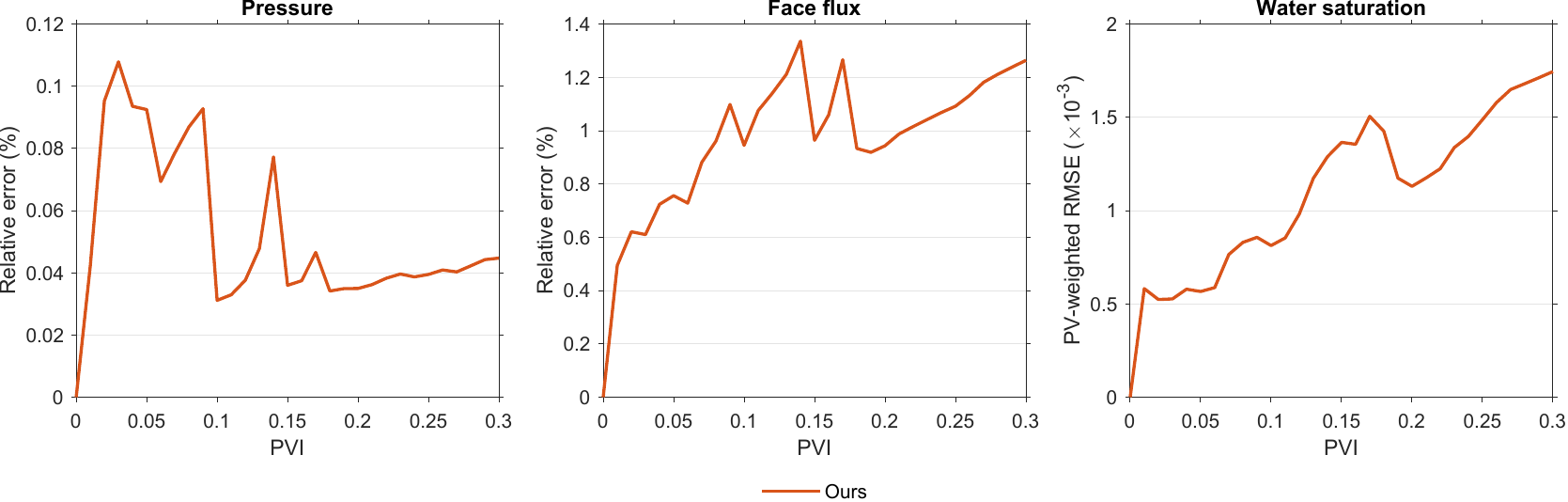}
    \captionof{figure}{Relative pressure and face-flux errors and pore-volume-weighted saturation RMSE of Ours for SPE10 Layer 32, using TPFA as the reference.}
    \label{fig:app-layer32-errors}
    \par\vspace{0pt}
    \includegraphics[width=0.78\linewidth]{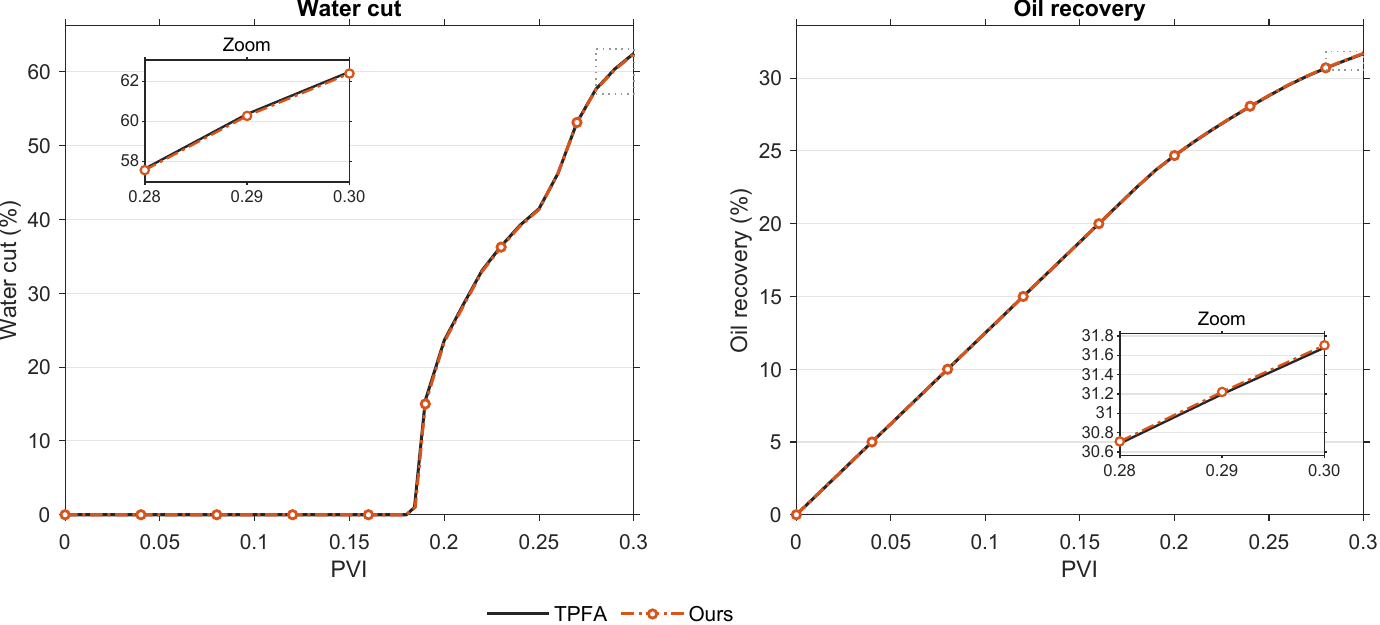}
    \captionof{figure}{Water-cut and oil-recovery responses of TPFA and Ours for SPE10 Layer 32.}
    \label{fig:app-layer32-production}
\end{figure}

\begin{figure}[p]
    \centering
    \includegraphics[width=0.50\linewidth]{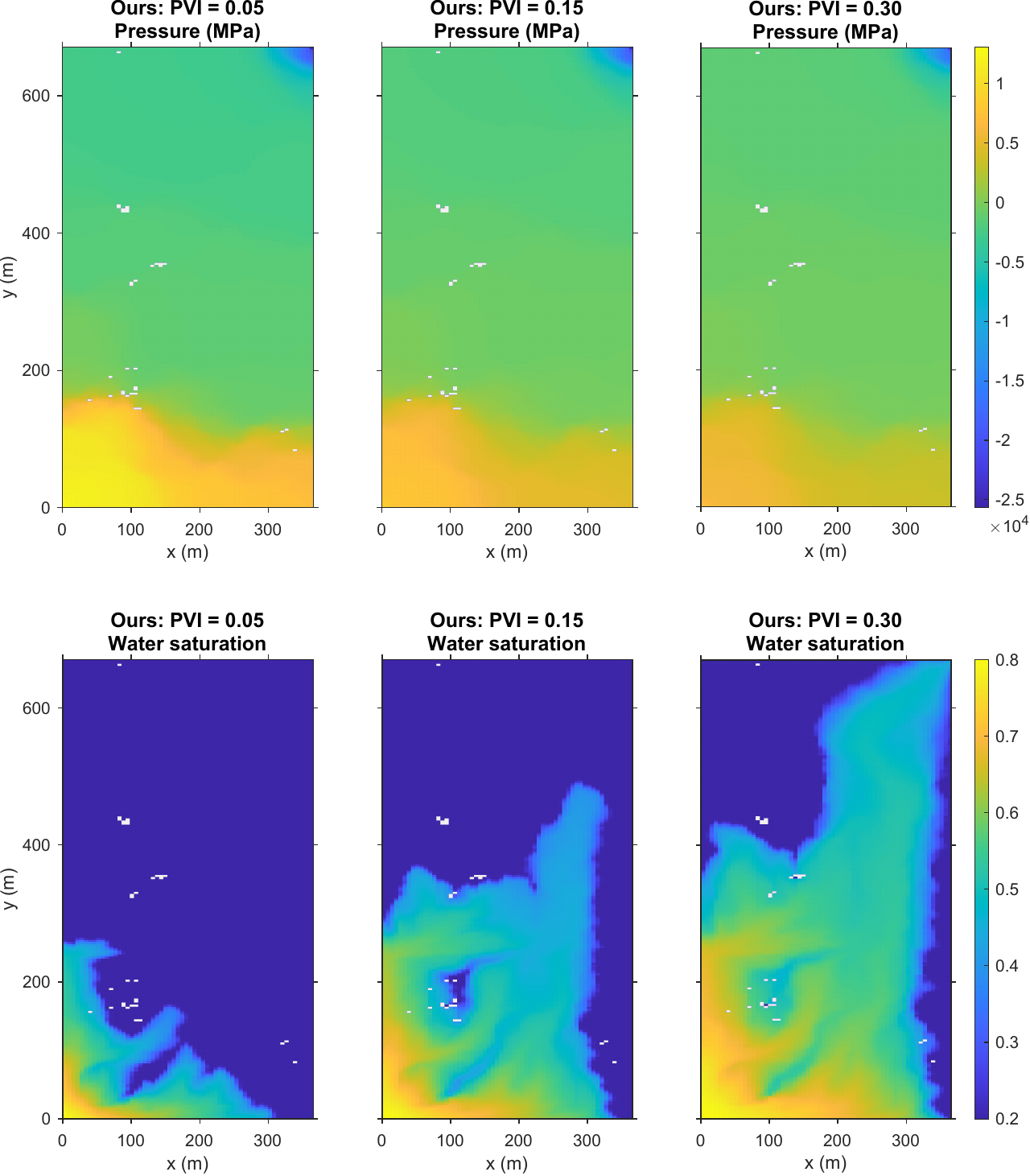}
    \captionof{figure}{Pressure and water-saturation snapshots from Ours for SPE10 Layer 33 at $\mathrm{PVI}=0.05$, $0.15$, and $0.30$.}
    \label{fig:app-layer33-snapshots}
    \par\vspace{0pt}
    \includegraphics[width=0.78\linewidth]{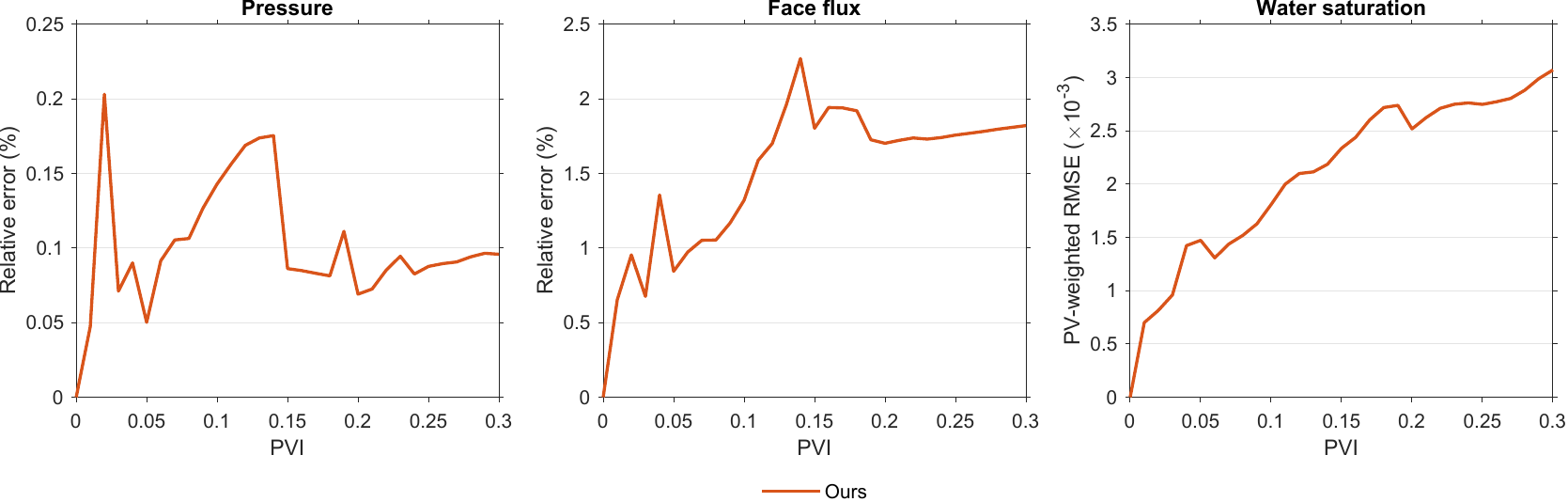}
    \captionof{figure}{Relative pressure and face-flux errors and pore-volume-weighted saturation RMSE of Ours for SPE10 Layer 33, using TPFA as the reference.}
    \label{fig:app-layer33-errors}
    \par\vspace{0pt}
    \includegraphics[width=0.78\linewidth]{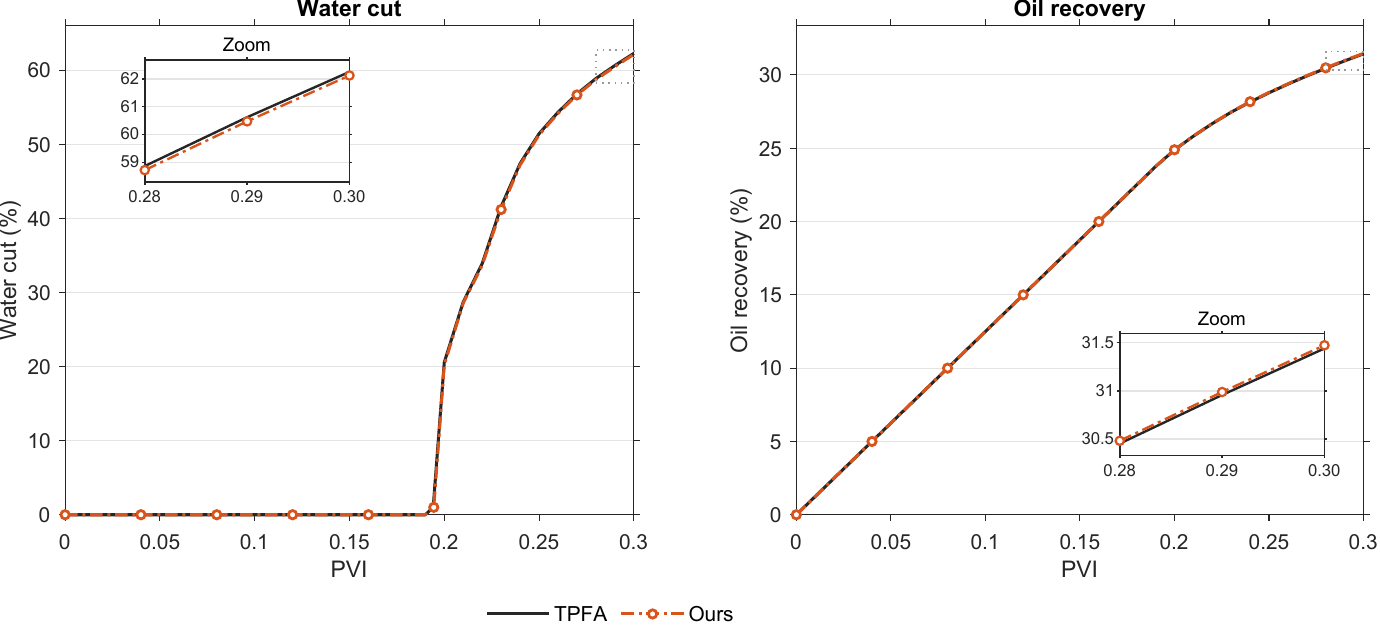}
    \captionof{figure}{Water-cut and oil-recovery responses of TPFA and Ours for SPE10 Layer 33.}
    \label{fig:app-layer33-production}
\end{figure}

\begin{figure}[p]
    \centering
    \includegraphics[width=0.50\linewidth]{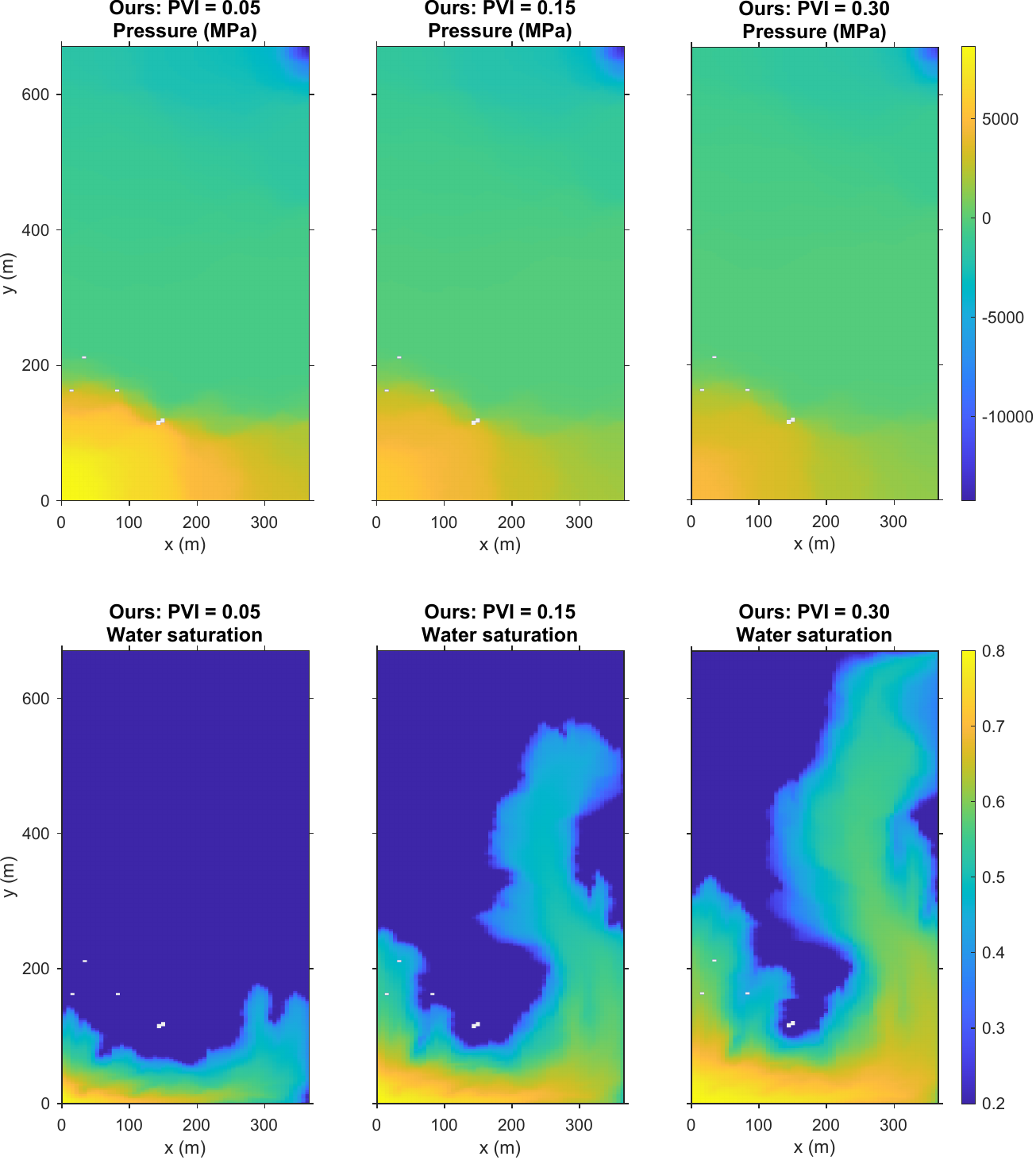}
    \captionof{figure}{Pressure and water-saturation snapshots from Ours for SPE10 Layer 34 at $\mathrm{PVI}=0.05$, $0.15$, and $0.30$.}
    \label{fig:app-layer34-snapshots}
    \par\vspace{0pt}
    \includegraphics[width=0.78\linewidth]{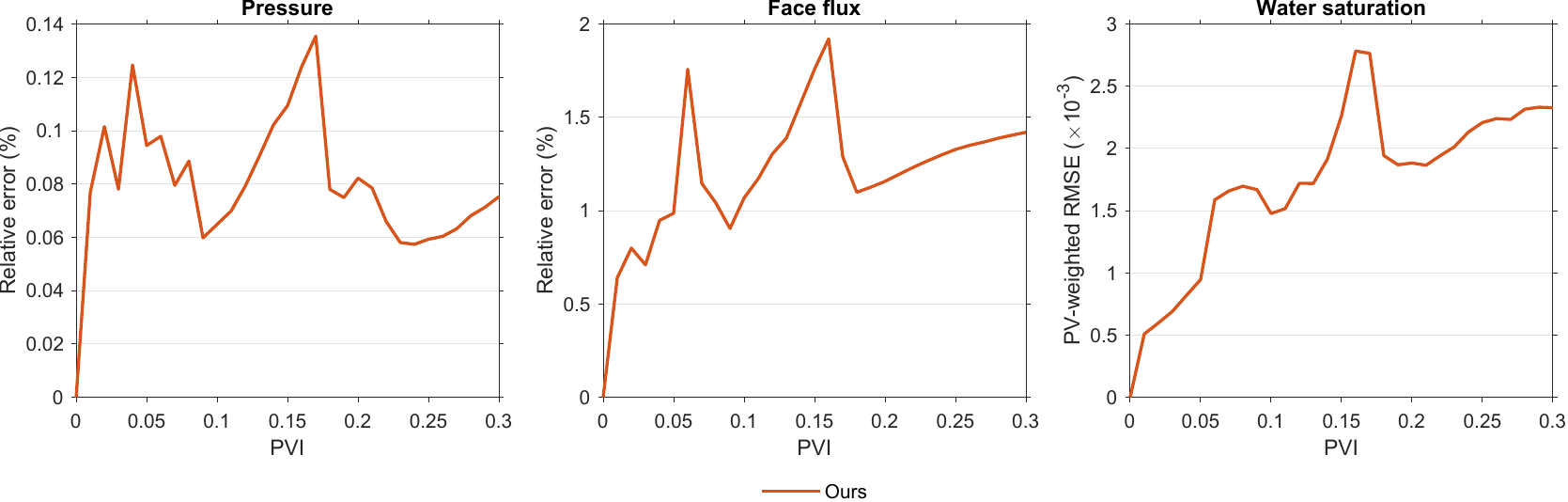}
    \captionof{figure}{Relative pressure and face-flux errors and pore-volume-weighted saturation RMSE of Ours for SPE10 Layer 34, using TPFA as the reference.}
    \label{fig:app-layer34-errors}
    \par\vspace{0pt}
    \includegraphics[width=0.78\linewidth]{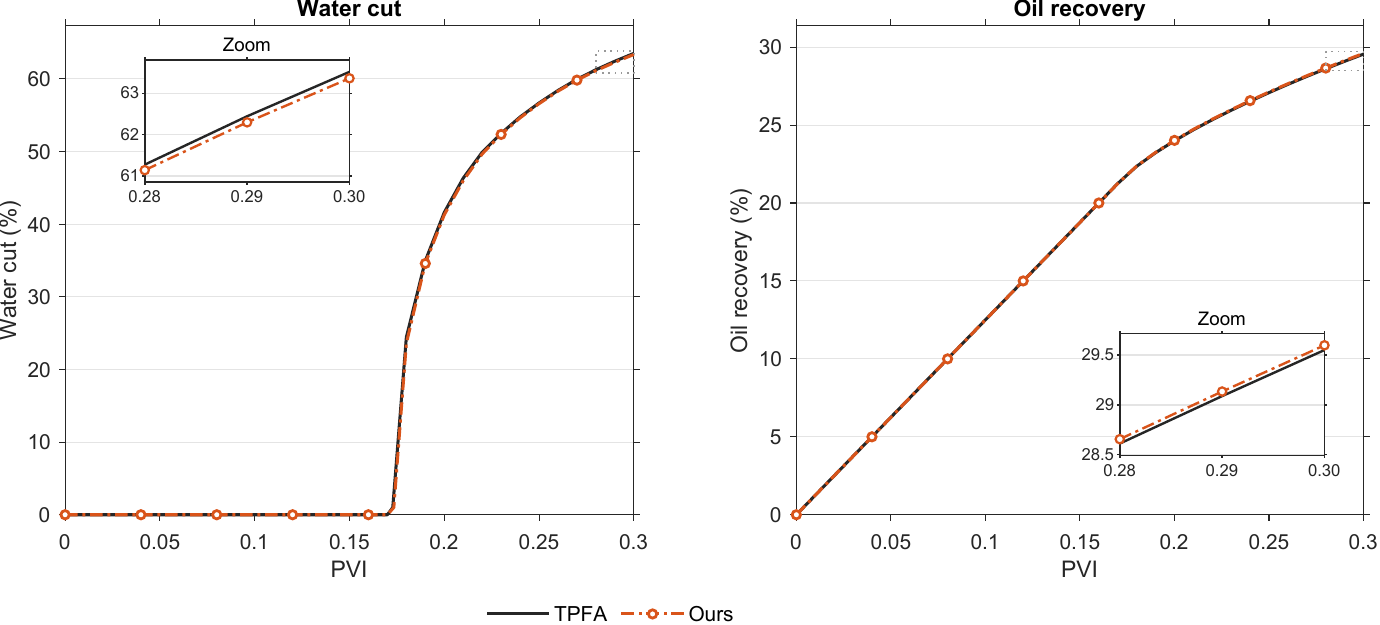}
    \captionof{figure}{Water-cut and oil-recovery responses of TPFA and Ours for SPE10 Layer 34.}
    \label{fig:app-layer34-production}
\end{figure}

\begin{figure}[p]
    \centering
    \includegraphics[width=0.50\linewidth]{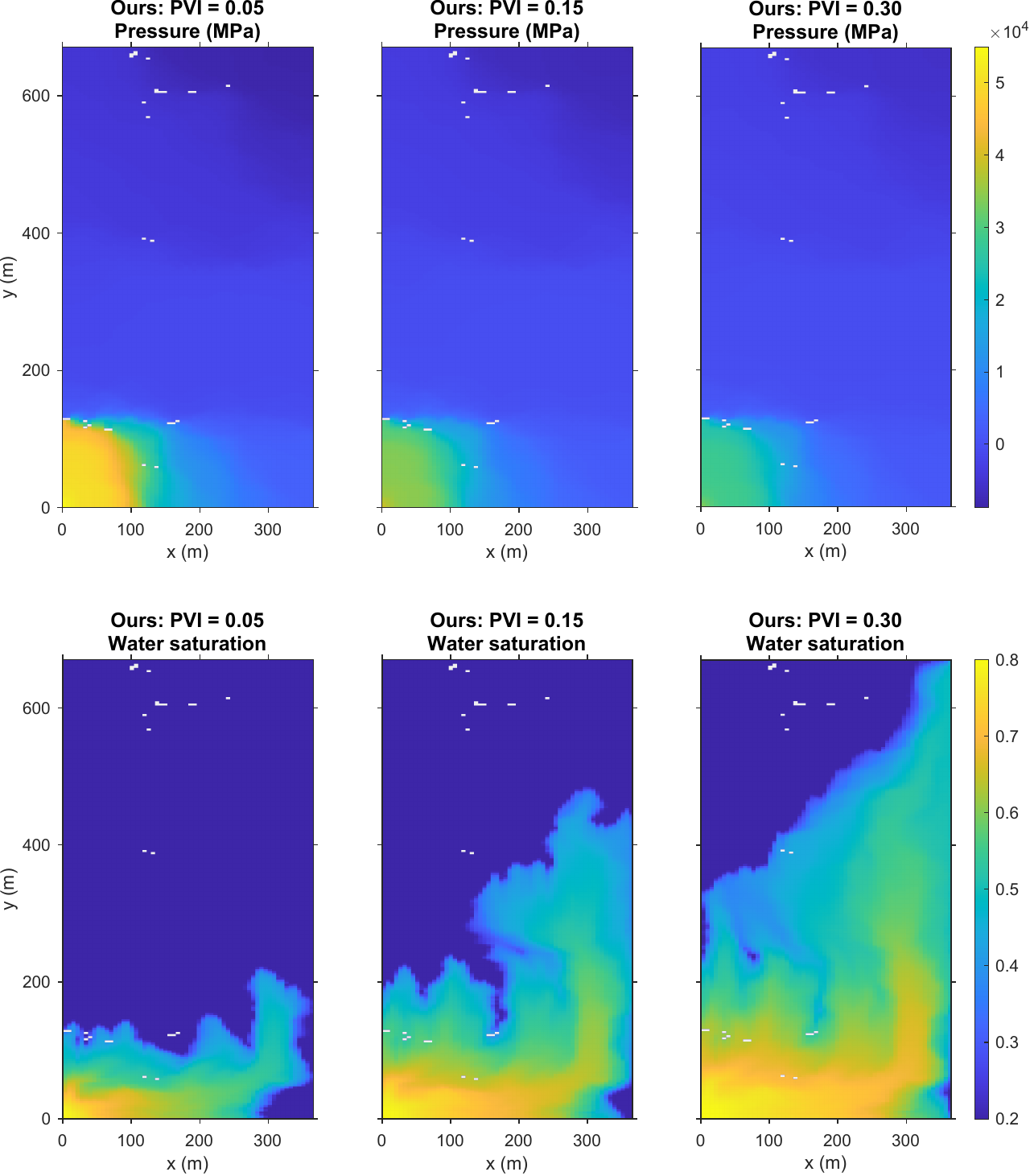}
    \captionof{figure}{Pressure and water-saturation snapshots from Ours for SPE10 Layer 35 at $\mathrm{PVI}=0.05$, $0.15$, and $0.30$.}
    \label{fig:app-layer35-snapshots}
    \par\vspace{0pt}
    \includegraphics[width=0.78\linewidth]{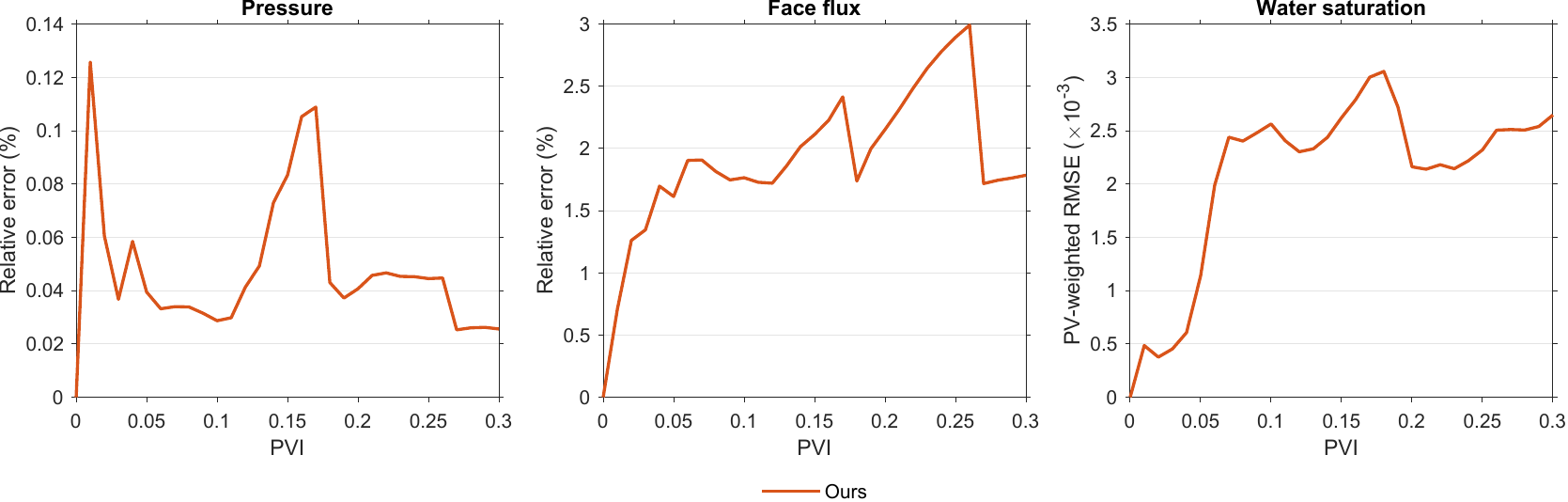}
    \captionof{figure}{Relative pressure and face-flux errors and pore-volume-weighted saturation RMSE of Ours for SPE10 Layer 35, using TPFA as the reference.}
    \label{fig:app-layer35-errors}
    \par\vspace{0pt}
    \includegraphics[width=0.78\linewidth]{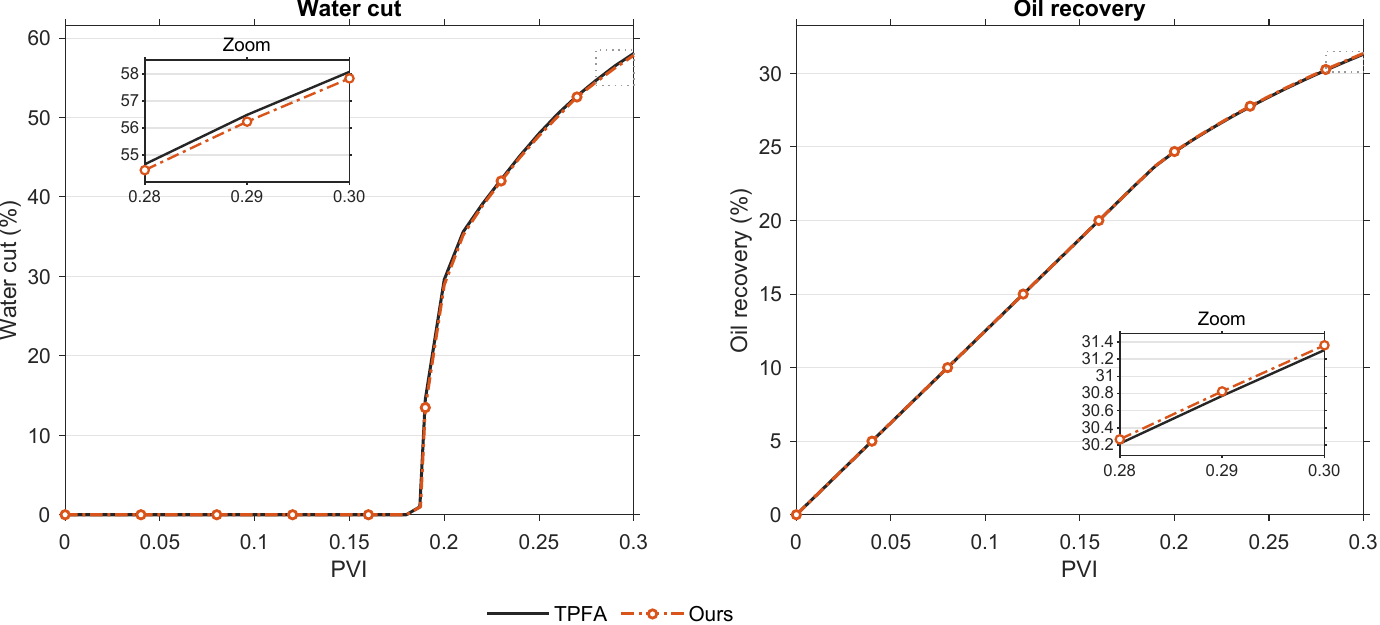}
    \captionof{figure}{Water-cut and oil-recovery responses of TPFA and Ours for SPE10 Layer 35.}
    \label{fig:app-layer35-production}
\end{figure}

\clearpage
\setcounter{table}{0}
\renewcommand{\thetable}{B.\arabic{table}}
\renewcommand{\theHtable}{B.\arabic{table}}
\section{Sensitivity Analysis}\label{app:sensitivity}
This appendix examines random-seed and time-discretization sensitivities for SPE10 Layer 31 up to PVI=0.30.

\subsection{Random Seed Sensitivity}
The baseline temporal settings and adaptation parameters are retained while the random seed is varied over 31, 47, and 73. Table~\ref{tab:seed-sensitivity} reports terminal errors against the corresponding TPFA reference and the final space sizes.

\par\smallskip\noindent\begin{minipage}{\linewidth}\centering
\captionof{table}{Random-seed sensitivity at PVI=0.30. Pressure and flux errors are relative errors (\%); saturation RMSE is pore-volume weighted and scaled by $10^3$.}
\label{tab:seed-sensitivity}
\small
\begin{tabular}{rrrrrrr}
\hline
Seed & Pressure (\%) & Flux (\%) & RMSE ($\times10^{-3}$) & $N_p$ & $N_{\mathrm{cand}}$ & Rank \\
\hline
31 & 0.1386 & 1.5594 & 2.8020 & 46 & 6208 & 5894 \\
47 & 0.1562 & 1.5760 & 2.6426 & 48 & 6208 & 5823 \\
73 & 0.1432 & 1.5816 & 2.8649 & 44 & 6208 & 5715 \\
\hline
\end{tabular}
\end{minipage}\par\smallskip

The terminal pressure and flux errors range from 0.1386\% to 0.1562\% and from 1.5594\% to 1.5816\%, respectively. All three runs finish with 6208 candidates, while the patch count varies from 44 to 48. The retained ranks are 5894, 5823, and 5715 for seeds 31, 47, and 73, respectively.

\subsection{Time-Discretization Sensitivity}
The pressure update interval is reduced from $6.25\times10^{-5}$ to $3.125\times10^{-5}$ PVI, and the transport CFL factor from 0.025 to 0.0125. Trajectories are compared at common output points spaced by 0.01 PVI, using the refined trajectory as the denominator of each relative difference.

Table~\ref{tab:time-sensitivity} includes TPFA, PA-Static-1024, online adaptation, and a common-space diagnostic. Both temporal settings use the baseline online run's final space of 46 patches and 6208 candidates throughout PVI=0--0.30 in the common-space diagnostic.

\par\smallskip\noindent\begin{minipage}{\linewidth}\centering
\captionof{table}{Maximum differences between the two temporal settings over the common output points. Pressure and flux differences use relative Euclidean norms; saturation differences use the pore-volume-weighted relative $L^2$ norm. All differences are in percent.}
\label{tab:time-sensitivity}
\small
\begin{tabular}{lrrrr}
\hline
Configuration & Pressure (\%) & Flux (\%) & Saturation (\%) & Check \\
\hline
TPFA & 0.0042 & 0.0097 & 0.0285 & Met \\
PA-Static-1024 & 0.0035 & 0.0054 & 0.0217 & Met \\
Common final space & 0.0039 & 0.0096 & 0.0278 & Met \\
Online adaptation & 0.0773 & 1.6374 & 0.3143 & Not met \\
\hline
\end{tabular}
\end{minipage}\par\smallskip

The diagnostic criteria are a maximum saturation difference of 0.1\%, a water-cut difference of one percentage point, and a breakthrough difference of 0.002 PVI. The online-adaptive pair has a maximum saturation difference of 0.3143\%, exceeding the prescribed threshold of 0.1\%. Its final patch counts are 46 and 40, and its accepted-update counts are 17 and 14. On the common fixed space, the maximum saturation difference is 0.0278\%.

\clearpage
\setcounter{table}{0}
\renewcommand{\thetable}{C.\arabic{table}}
\renewcommand{\theHtable}{C.\arabic{table}}
\section{Additional Comparison Data}\label{app:comparison-details}
This appendix provides accepted spatial-update counts, saved-state error maxima, and TPFA production references. Unrounded terminal metrics and all 31 saved PVI states per method and layer are supplied in \texttt{table\_data}.

\begin{center}\begin{minipage}{\linewidth}\centering
\centering
\captionof{table}{Accepted spatial updates of Ours over PVI=0--0.30.}
\label{tab:accepted-updates}
\begingroup
\small
\setlength{\tabcolsep}{5pt}
\renewcommand{\arraystretch}{1.08}
\begin{tabular}{rrrrrr}
\toprule
Layer & Total & Pressure times & Redistributions & Refinements & Augmentations \\
\midrule
31 & 17 & 9 & 2 & 7 & 8 \\
32 & 23 & 12 & 1 & 12 & 10 \\
33 & 14 & 9 & 2 & 6 & 6 \\
34 & 21 & 12 & 1 & 11 & 9 \\
35 & 17 & 10 & 1 & 8 & 8 \\
\bottomrule
\end{tabular}
\endgroup
\par\vspace{3pt}\begin{minipage}{0.98\linewidth}\footnotesize Pressure times counts distinct pressure stages with at least one accepted update. Refinements are local corner refinements. Rejected proposals are not counted. Layer 32 uses the quality-recovery policy.\end{minipage}
\end{minipage}\end{center}

\begin{center}\begin{minipage}{\linewidth}\centering
\centering
\captionof{table}{Maximum errors over the 31 saved PVI states from 0 to 0.30.}
\label{tab:saved-state-maxima}
\begingroup
\footnotesize
\setlength{\tabcolsep}{5pt}
\renewcommand{\arraystretch}{1.08}
\begin{tabular}{llrrrr}
\toprule
Layer & Method & $\max E_p$ (\%) & $\max E_q$ (\%) & $\max E_S$ (\%) & $\max R_{S,\mathrm{PV}}$ ($\times10^{-3}$) \\
\midrule
31 & Ours & 0.1990 & 2.4434 & 0.9386 & 3.1273 \\
 & Global-Static-8192 & 0.9805 & 4.5038 & 2.4547 & 9.8844 \\
 & PA-Static-1024 & 1.5019 & 5.2062 & 2.4958 & 9.8864 \\
 & PA-Static-8192 & \textbf{0.1527} & \textbf{1.6663} & \textbf{0.4861} & \textbf{2.0194} \\
\midrule
32 & Ours & \textbf{0.1079} & \textbf{1.3362} & \textbf{0.3680} & \textbf{1.7456} \\
 & Global-Static-8192 & 1.1475 & 4.1213 & 2.3374 & 10.6127 \\
 & PA-Static-1024 & 1.0251 & 4.7679 & 2.4683 & 9.7190 \\
 & PA-Static-8192 & 0.1540 & 1.6336 & 0.4664 & 2.0980 \\
\midrule
33 & Ours & 0.2030 & 2.2698 & 0.7289 & 3.0701 \\
 & Global-Static-8192 & 0.8281 & 3.9381 & 2.3326 & 6.9451 \\
 & PA-Static-1024 & 0.6839 & 4.2382 & 2.7728 & 8.2904 \\
 & PA-Static-8192 & \textbf{0.0970} & \textbf{0.9401} & \textbf{0.4993} & \textbf{1.4200} \\
\midrule
34 & Ours & \textbf{0.1355} & 1.9212 & \textbf{0.6985} & \textbf{2.7837} \\
 & Global-Static-8192 & 2.1403 & 8.1973 & 4.3426 & 20.0243 \\
 & PA-Static-1024 & 2.2018 & 5.7285 & 3.4279 & 13.8839 \\
 & PA-Static-8192 & 0.3517 & \textbf{1.8143} & 0.8674 & 3.6228 \\
\midrule
35 & Ours & 0.1258 & 2.9920 & 0.6868 & 3.0564 \\
 & Global-Static-8192 & 2.0776 & 9.3565 & 5.0370 & 19.0191 \\
 & PA-Static-1024 & 1.2399 & 5.3456 & 3.7483 & 14.7864 \\
 & PA-Static-8192 & \textbf{0.1122} & \textbf{1.5911} & \textbf{0.4040} & \textbf{1.9410} \\
\bottomrule
\end{tabular}
\endgroup
\par\vspace{3pt}\begin{minipage}{0.98\linewidth}\footnotesize Each column is maximized independently over the 31 saved states spaced by 0.01 PVI. Bold numbers identify the smallest maximum within each layer and column. Ours uses the configurations in Table~\ref{tab:hyperparams}.\end{minipage}
\end{minipage}\end{center}

\begin{center}\begin{minipage}{\linewidth}\centering
\centering
\captionof{table}{TPFA production reference values for SPE10 Layers 31--35.}
\label{tab:tpfa-production}
\begingroup
\small
\setlength{\tabcolsep}{5pt}
\renewcommand{\arraystretch}{1.08}
\begin{tabular}{rrrr}
\toprule
Layer & Breakthrough PVI & Terminal water cut (\%) & Terminal oil recovery (\%) \\
\midrule
31 & 0.153327 & 66.0173 & 28.0298 \\
32 & 0.184296 & 62.4837 & 31.6800 \\
33 & 0.194160 & 62.2585 & 31.4390 \\
34 & 0.172832 & 63.5235 & 29.5516 \\
35 & 0.187121 & 58.0716 & 31.3055 \\
\bottomrule
\end{tabular}
\endgroup
\par\vspace{3pt}\begin{minipage}{0.98\linewidth}\footnotesize Terminal values are at PVI=0.30; breakthrough is at 1\% water cut. Table~\ref{tab:production} uses the unrounded reference values.\end{minipage}
\end{minipage}\end{center}

\FloatBarrier

\bibliographystyle{cas-model2-names}
\bibliography{cas-refs.bib}

\end{document}